\documentclass[twocolumn]{aastex631}

\usepackage{amsmath}

\shorttitle{TNOs in crowded Galactic bulge images}
\shortauthors{Zahabi et al.}

\graphicspath{{./}}

\newcommand{\nRerun}{58}

\newcommand{\nAlerts}{35}
\newcommand{\nReKnown}{13}
\newcommand{\nNew}{nine}

\newcommand{\nNewPrev}{five}
\newcommand{\nReRej}{13}
\newcommand{\reRejList}{S29 chain~0, S29 chain~1, S15 chain~0, S8 chain~0, S21 chain~1, S21 chain~2, S21 chain~3, S4 chain~2, N13 chain~0, N16 chain~1, N7 chain~0, S3 chain~0, S12 chain~0}
\newcommand{\falseOld}{68}
\newcommand{\falseNew}{46}
\newcommand{\nullOld}{60}
\newcommand{\nullNew}{66}
\newcommand{\gateOld}{24}
\newcommand{\gateNew}{23}
\newcommand{\dDepth}{0.16}
\newcommand{\nDepth}{464}
\newcommand{\dDepthLo}{0.07}
\newcommand{\dDepthHi}{0.30}
\newcommand{\nPlant}{17}
\newcommand{\nPlantAlert}{14}
\newcommand{\dMfifty}{0.22}
\newcommand{\dMfiftyLo}{0.14}
\newcommand{\dMfiftyHi}{0.33}
\newcommand{\mFiftyOld}{25.27}
\newcommand{\mFiftyNew}{25.52}
\newcommand{\nCand}{22}
\newcommand{\nObjTO}{25}
\newcommand{\newList}{B29 to B37}
\newcommand{\bAugText}{For B37, forced stacks on chip S29 reach a combined S/N of 12.8, and none of 60 controls exceeds 6.9. August 2 to 5 give S/N 8.3, 5.9, 5.0, and 7.0 where 8.6, 5.4, 5.7, and 6.9 are expected; August 6 shows nothing where 3.1 is expected. The four August positions and the three July nights fit one bound orbit at a geocentric distance of 34.5 to 35.8\,au. The rule was set before the August images were downloaded, and 91\% of planted objects at 0.8 times the brightness of B37 exceed every control. The blind August search of S29 has the source in its peak lists on August 2 and 5 only, too few nights for a chain. That search gives one chain above the threshold (comb 10.4), 610\,arcsec from B37; we reject it, because it has no peak on its track on August 2, where an S/N of 12.7 is expected. By the definition of Section~\ref{sec:recovery}, B37 is recovered, and Table~\ref{tab:confirmed} lists it.}
\newcommand{\bAugRow}{S29: 12.8, reached by 0 of 60 controls; recovered on 4 nights}

\begin{document}

\title{Trans-Neptunian Objects in Crowded Galactic Bulge Images: a Shift-and-Stack Search of Archival DECam Time-Domain Data}

\author{S. Zahabi}
\affiliation{Independent researcher}
\author{Z. Potvin}
\affiliation{Independent researcher}
\author{M. Potvin}
\affiliation{Independent researcher}

\begin{abstract}
Surveys for trans-Neptunian objects (TNOs) usually avoid low Galactic latitudes, where dense star fields hide faint moving sources and add false detections. We report a blind shift-and-stack search for TNOs in archival Dark Energy Camera (DECam) images of a crowded Galactic bulge field at Galactic longitude $5\fdg1$, Galactic latitude $-7\fdg9$, and ecliptic latitude $-5\arcdeg$. The Multiband Imaging Survey for High-Alpha PlanetS (MISHAPS; NOIRLab program 2019A-0315) took about 80 $r$-band exposures of 150\,s per night on eight nights in 2021 July and six nights in 2021 August. The pipeline subtracts templates built from the other nights, stacks each night's difference images along about 940 trial motions for objects at 20 to 150\,au, links the nightly detections into orbits, and sets each chip's detection threshold from null searches along motion directions that no TNO follows. Planted artificial objects give a median 50\% completeness magnitude of $r = 25.3$ per chip in 2021 July. A first search of 28 of the 62 CCDs, about 1.3\,deg$^2$ before masking, finds ten slow-moving objects at magnitudes $r = 22.6$ to 25.2. Five of them, at heliocentric distances of 31 to 46\,au, have two-month arcs: each one appears again on two or more nights in the images of the other month. Two more, at about 34 and 47\,au, are recovered in August on one and two nights. The other three are seen only in July, on 3 to 5 nights within about one week, because by August they had left the imaged field or sat at a chip edge; their distances are poorly constrained. An extended search of 61 CCDs in 2021 July and 61 CCDs on six nights in 2023 May and June adds 17 objects. Four new 2021 objects are recovered in August, and two 2023 objects are confirmed over an 11-day arc, at 32 to 48\,au. A second search of \nRerun\ of the July CCDs, with a finer star subtraction that reaches a median \dMfifty\,mag deeper on \nPlant\ CCDs with planted objects, adds \nNew\ objects at $r = 25.3$ to 26.0, before the flux-loss correction. One of them, found by hand below the automatic threshold, is recovered on four August nights, at about 36\,au; the other eight are candidates seen only in July. The rate of false tracks is not clearly lower. In total, 14 objects are confirmed with positions in two observing runs, and \nCand\ remain candidates from a single run. Each blind detection of the first search uses 200 to 400 archival exposures (8 to 17 hours of open shutter). Positions measured the same way for 35 numbered asteroids agree with Jet Propulsion Laboratory (JPL) ephemerides to 0.091\,arcsec root mean square (rms), and independent orbit fits with Find\_Orb agree with the pipeline's distances and inclinations. The search of one CCD takes about 30 minutes on one consumer graphics processing unit (GPU). Archival bulge time-domain surveys can therefore yield faint TNOs, and this search tests on the ground the TNO science planned for the Galactic Bulge Time Domain Survey of the Nancy Grace Roman Space Telescope.
\end{abstract}


\section{Introduction} \label{sec:intro}

Trans-Neptunian objects (TNOs) record how the outer solar system formed and evolved, and surveys have found several thousand of them. Most surveys point along the ecliptic but avoid the Galactic plane, because dense star fields raise the detection threshold, add false detections from residuals of stars, and cost observing time. The stretch of the ecliptic that crosses the Galactic bulge therefore remains less searched than the rest. \citet{Holman2026} describe a large example: the dwarf planet candidate 2026~ED138, with absolute magnitude $H_V = 3.19$, stayed unknown near the crowded Galactic plane until the Vera C. Rubin Observatory found it, and they argue that more such objects lie within $10\arcdeg$ of the plane. \citet{Mroz2026} then identified 102 earlier detections of the object in Optical Gravitational Lensing Experiment (OGLE) images of crowded bulge and disk fields from 2011 to 2024.

Shift-and-stack, also called digital tracking, sums many exposures along the motion of a hypothetical object, so the sum reaches objects below the limit of a single exposure \citep{Gladman1998,Bernstein2004}. Graphics processing units (GPUs) make blind searches over many trial motions practical: KBMOD searches more than $10^{10}$ trajectories in under a minute on a single consumer GPU \citep{Whidden2019}. Archival time-domain data already yield TNOs with this approach. \citet{Whidden2019} found 39 new Kuiper belt objects in DECam images from the High Cadence Transient Survey (HiTS), a supernova survey. \citet{Smotherman2021} ran KBMOD on difference images and reported 75 new moving objects as faint as $VR = 25.0$. \citet{Jongma2026} found a Neptune Trojan in archival Zwicky Transient Facility (ZTF) difference images. The DECam Ecliptic Exploration Project (DEEP) uses the method in a dedicated survey \citep{Trilling2024,Trujillo2024,Bernardinelli2024,Napier2024,Smotherman2024}.

Microlensing and other time-domain programs observe bulge fields at the cadence that shift-and-stack needs: dozens of exposures per night on consecutive nights. The Galactic Bulge Time Domain Survey of the Nancy Grace Roman Space Telescope will observe bulge fields at high cadence for years, and \citet{Gould2014} predicts that such a survey will detect about 5000 Kuiper belt objects, an estimate that \citet{Gaudi2019} adopt. \citet{Gould2014} proposed searching microlensing fields for Kuiper belt objects: subtracting a deep reference image removes the crowded stars, and combining the many difference images reveals objects too faint for a single exposure. That paper applies the idea to space-based surveys and to ground-based ones; our search follows it with archival ground-based images. A ground-based search of archival bulge data shows how crowding limits that science, and it adds TNOs from a part of the ecliptic that surveys avoid.

This paper presents a blind shift-and-stack search of one such data set: DECam images of a bulge field that the MISHAPS program took in 2021. The paper makes these contributions:
\begin{enumerate}
\item A search method for crowded bulge fields: difference imaging against templates from other nights, a quarter-night consistency test for every detection, and a detection threshold for each chip from null searches along motion directions that no TNO follows.
\item The completeness and false-alarm rate of the method, measured on each chip with planted objects and null searches.
\item Ten objects from a first search of 28 CCDs, with positions measured in the format of the Minor Planet Center (MPC): five TNOs at 31 to 46\,au with two-month arcs, two objects recovered in the other month on one and two nights, and three July-only candidates with arcs of about one week.
\item An extended search of the 2021 and 2023 data that adds 17 objects: six confirmed with positions in two runs, and 11 candidates (Section~\ref{sec:extended}).
\item A second search of \nRerun\ of the 2021 July CCDs with a finer star subtraction, which adds \nNew\ objects: one recovered in August, and eight July-only candidates (Section~\ref{sec:rerun}).
\end{enumerate}
Section~\ref{sec:data} describes the data, Section~\ref{sec:method} the method, and Section~\ref{sec:results} the results. Section~\ref{sec:discussion} discusses the cost of crowding, the limits of the data, and the next steps, and Section~\ref{sec:conclusions} summarizes the conclusions.

\section{Data} \label{sec:data}

The images come from NOIRLab program 2019A-0315 (PI M.~Penny), part of the Multiband Imaging Survey for High-Alpha PlanetS \citep[MISHAPS;][]{Crisp2025}. The image headers list M.~T.~Penny, J.~Kl\"uter, and A.~Crisp as observers. The program observed a field toward the Galactic bulge with the Dark Energy Camera \citep[DECam;][]{Flaugher2015} on the 4\,m Blanco telescope at Cerro Tololo Inter-American Observatory (MPC observatory code W84). DECam has 62 science charge-coupled devices (CCDs) of $2048 \times 4096$ pixels at 0.263\,arcsec per pixel, so each CCD covers about 0.045\,deg$^2$ and the camera covers a field about $2\fdg2$ across. The field center lies at right ascension $277\fdg14$ and declination $-28\fdg30$ (J2000), which is Galactic longitude $5\fdg1$, Galactic latitude $-7\fdg9$, and ecliptic latitude $-5\fdg0$.

The program took 150\,s exposures in the $r$ and $z$ bands. This search uses the $r$-band exposures from two runs in 2021: eight nights from July 5 to 12, about 80 exposures per night, and six nights from August 2 to 7 (Table~\ref{tab:nights}). Nights carry the local date at the start of the night. The field reached opposition on 2021 June 28, one week before the July run and five weeks before the August run. The program also observed the field on eight nights in 2019 and six nights in 2023. Planted objects on chip S4 show that those seasons reach less deep or less complete: the 50\% completeness magnitude is $r = 23.8$ in 2019, and the 2023 data reach a maximum efficiency of only 72\%. The first search therefore uses the 2021 data. Section~\ref{sec:extended} extends the search to all CCDs in 2021 July and to the six 2023 nights, 2023 May 30 to June 1 and June 8 to 10.

\begin{figure}
\centering
\includegraphics[width=\columnwidth]{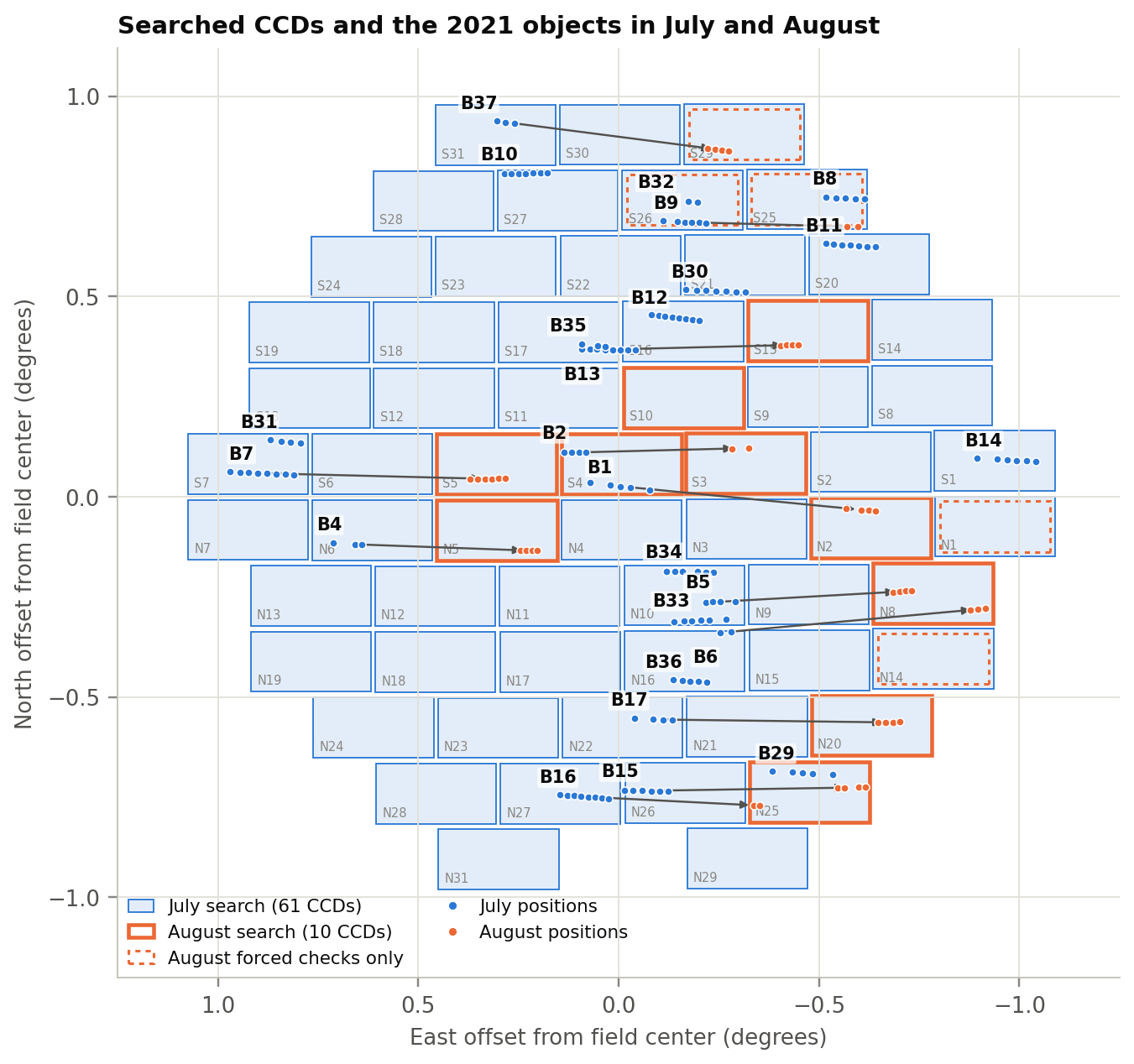}
\caption{The DECam field, centered at right ascension $277\fdg14$ and declination $-28\fdg30$. Filled blue CCDs: the July 2021 search (61 CCDs). Orange outlines: the blind August 2021 search (10 CCDs). Dotted orange outlines: August CCDs used only for the forced checks of Section~\ref{sec:detections} (S25, S26, and S29) and of Section~\ref{sec:rerun} (N1, N14, and S29). Dots: positions of the \nObjTO\ objects found in 2021, in July (blue) and August (orange); arrows join each object's mean July and August positions. Between the two runs, each object moves $0\fdg4$ to $0\fdg6$ west, onto a different CCD. B8, B10, B11, B12, B14, and B29 to B36 have no August positions. The 2023 objects are not shown, because the 2023 pointings place them on CCDs that do not match this 2021 map.\label{fig:footprint}}
\end{figure}

The search starts from the images of the DECam Community Pipeline \citep{Valdes2014}, which come with a world coordinate system (WCS) and photometric zero points calibrated against Gaia Data Release~3 \citep[DR3;][]{Gaia2016,Gaia2023}. The NOIRLab Astro Data Archive provides the images. Figure~\ref{fig:footprint} shows the CCDs this paper searches.

\begin{deluxetable}{lccccc}
\tablecaption{Nights of 2021 in the search\label{tab:nights}}
\tablehead{\colhead{Night} & \colhead{$N_\mathrm{exp}$} & \colhead{Span} & \colhead{FWHM} & \colhead{Depth} & \colhead{Masked} \\
\colhead{} & \colhead{} & \colhead{(h)} & \colhead{(arcsec)} & \colhead{($r$, $5\sigma$)} & \colhead{}}
\startdata
July 5 & 71 & 7.5 & 1.23 & 25.88 & 16\% \\
July 6 & 49 & 5.1 & 1.40 & 25.50 & 18\% \\
July 7 & 80 & 8.4 & 1.08 & 26.32 & 17\% \\
July 8 & 80 & 8.3 & 0.92 & 26.69 & 12\% \\
July 9 & 82 & 8.5 & 1.02 & 26.25 & 15\% \\
July 10 & 72 & 7.7 & 1.14 & 25.42 & 13\% \\
July 11 & 81 & 8.3 & 1.18 & 25.92 & 19\% \\
July 12 & 70 & 8.3 & 1.42 & 25.11 & 18\% \\
August 2 & 67 & 6.9 & 0.92 & 26.53 & 13\% \\
August 3 & 68 & 6.9 & 1.26 & 25.73 & 19\% \\
August 4 & 68 & 7.0 & 1.01 & 26.00 & 14\% \\
August 5 & 67 & 6.9 & 1.03 & 26.22 & 14\% \\
August 6 & 67 & 7.0 & 1.40 & 25.14 & 19\% \\
August 7 & 22 & 2.6 & 1.24 & 23.92 & 18\% \\
\enddata
\tablecomments{Medians over the first 20 July chips searched and the 7 August chips: number of $r$ exposures, time span of the night, seeing as full width at half maximum (FWHM), $5\sigma$ depth of the night's stack along a TNO motion, and the fraction of pixels masked.}
\end{deluxetable}

\section{Method} \label{sec:method}

The pipeline processes each CCD and each run separately. A GPU runs the image steps; the linking and vetting steps run on the central processing unit.

\subsection{Templates, difference images, and masks} \label{sec:diff}

The pipeline maps every exposure onto a reference grid, the sharpest exposure near the median pointing, with a coarse WCS map per exposure. For each night, the template is the median of the good exposures of the other nights, so a TNO, which moves by at least 20\,arcsec per day at these distances, does not subtract itself. A kernel fit matches the template to every exposure: a $19 \times 19$ pixel delta-function basis in eight tiles, blended bilinearly, with a linear background in each tile. The fit also gives each exposure's photometric scale. The difference images then pass through a point-spread function (PSF) matched filter, which gives a flux map and an inverse-variance map for every exposure.

Crowding leaves residuals at the positions of bright and variable stars, so the pipeline removes or down-weights them in four steps:
\begin{enumerate}
\item It clips pixels with $|S/N| > 5$ in one exposure and no support in the neighboring exposures: cosmic rays, satellite trails, and fast movers.
\item It subtracts from every exposure a running median in time (a window of 2\,h on each side) of the flux maps at each sky position. This removes slowly varying residuals from variable stars and from seeing-dependent PSF mismatch. A TNO stays on a pixel for a small part of the window, so the median barely sees it.
\item It masks saturated stars and their bleed trails, overflowed pixels (raw values below $-5000$ analog-to-digital units), and pixels whose scatter in time exceeds five times the typical value. Pixels with a smaller excess get weights reduced by the square of the excess.
\item It caps the S/N of every pixel in a single exposure at 12, so one exposure adds at most $12/\sqrt{N}$ to a stack of $N$ exposures.
\end{enumerate}
The pipeline drops exposures with FWHM above 9 pixels (2.4\,arcsec). On a typical night, it masks 12\% to 19\% of the pixels (Table~\ref{tab:nights}) and down-weights another 15\% to 27\%.

\subsection{Second star subtraction} \label{sec:sub2}

The second search of 2021 July (Section~\ref{sec:rerun}) changes the templates and the kernel tiles of Section~\ref{sec:diff}:
\begin{itemize}
\item Templates matched in seeing: the exposures of each night are split by FWHM into four groups of equal size, and each group gets its own template. The template is the median of 50 exposures of the other nights, those with the FWHM closest to, and not above, that of the sharpest exposure of the group. If only 30 to 49 exposures are that sharp, the template uses those; with fewer than 30, it uses the 50 sharpest exposures available. The first subtraction uses one template per night, the median of all the exposures of the other nights in its pool.
\item Template pool: up to 400 exposures over the full range of seeing, with a zero point within 0.5\,mag of the best. The first subtraction uses the sharpest 40\% of the exposures, at most 150, within 0.35\,mag.
\item Kernel tiles: 32 tiles per CCD (8 by 4) instead of eight (4 by 2), with the same $19 \times 19$ pixel kernel.
\end{itemize}
The masks, trial motions, quarter-night test, linker, null searches, and thresholds stay the same.

\subsection{Shift-and-stack search} \label{sec:sas}

\begin{figure}
\centering
\includegraphics[width=\columnwidth]{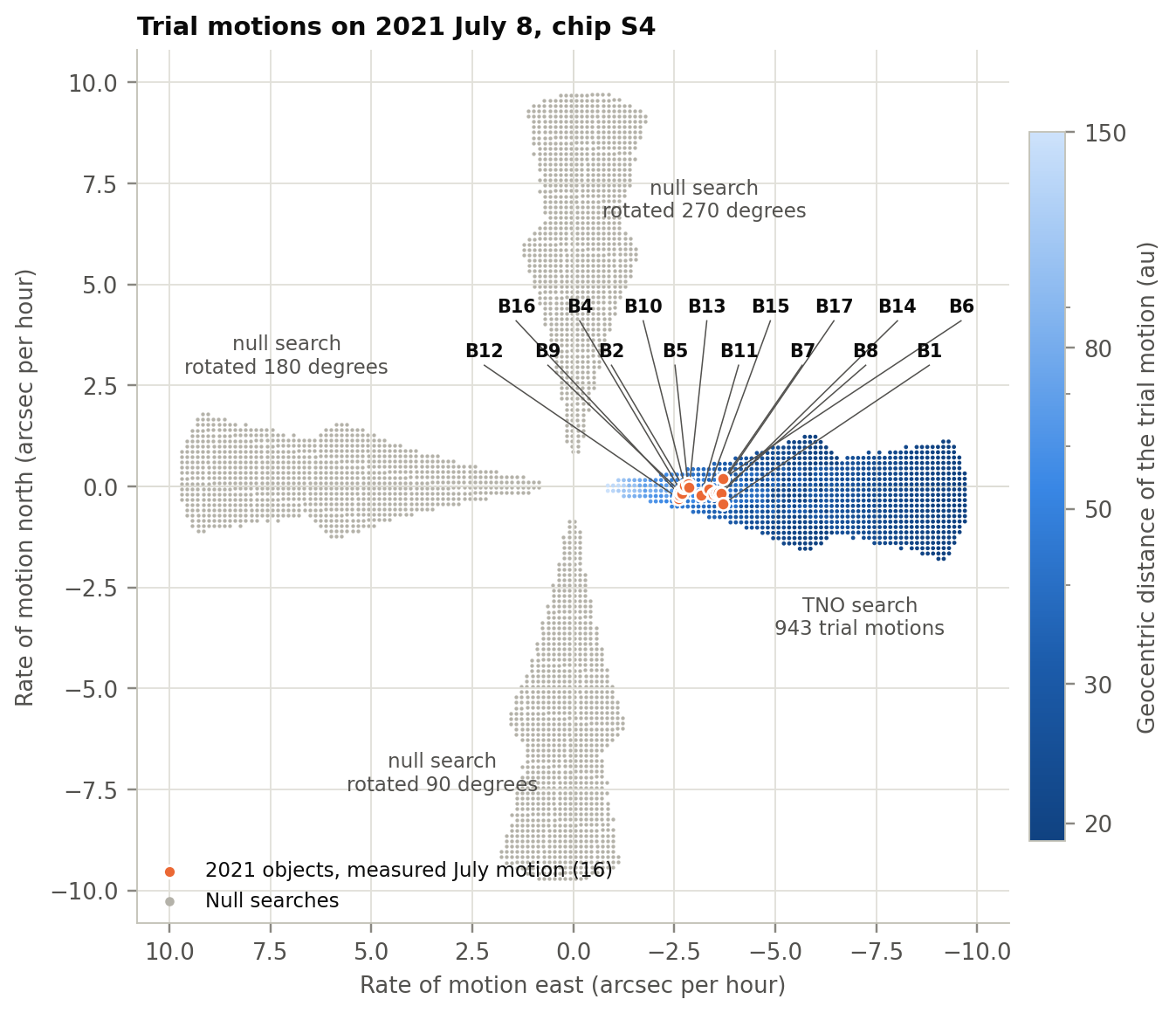}
\caption{Trial motions on 2021 July 8 for chip S4, as rates of motion east and north. Blue: the TNO search, bound orbits at 20 to 150\,au, shaded by geocentric distance. Gray: the same grid rotated by 90, 180, and 270 degrees for the null searches (Section~\ref{sec:null}), which no object at these distances follows. Orange: the measured July motions of the 16 objects that the first and extended searches found in 2021.\label{fig:rates}}
\end{figure}

For every night, the pipeline builds a grid of trial motions that covers bound orbits at heliocentric distances of 20 to 150\,au near opposition, with a spacing of 0.5 pixels per hour, so the position error stays below 1.5 pixels at the ends of a night. The grid holds about 940 trial motions per night (Figure~\ref{fig:rates}). Each trial motion adds the topocentric parallax of the observatory for its distance. For each night and trial motion, the pipeline sums the matched-filter maps of all exposures along the motion, weighted by inverse variance, and keeps local maxima with S/N of 5 or more. It calibrates the S/N on each chip and night with the robust scatter of the S/N maps of 24 trial motions from the null searches (Section~\ref{sec:null}); the calibration factor ranges from 1.0 on the best nights to 3.1 on the shortest night.

Every nightly peak must pass a quarter-night consistency test. The pipeline splits the night into four quarters, measures the flux of the peak in each quarter, and keeps the peak only if at least three quarters have data, the flux $\chi^2$ per degree of freedom across the quarters stays below 5.5, and no quarter carries more than 65\% of the summed $(S/N)^2$. A moving object contributes at constant flux all night; flares, bursts, and detector artifacts that depend on the dither position do not.

\subsection{Linking across nights} \label{sec:link}

The pipeline links peaks from different nights with geocentric two-body orbits. It first tests pairs of peaks on a grid of inverse geocentric distance from 1/155 to 1/17 per au, then fits six orbit parameters to all matched nights. A chain needs three or more nights, a reduced $\chi^2$ below 3, a heliocentric distance of 18 to 160\,au, and a heliocentric speed below the escape speed. The combined S/N of a chain, comb, is the sum of its nightly S/N divided by the square root of the number of nights.

\subsection{False-alarm control with null searches} \label{sec:null}

The pipeline runs the same search, with the same masks and calibration, along three null directions: trial motions rotated by 90, 180, and 270 degrees from the direction of TNO motion. No object at 20 to 150\,au moves that way near opposition. The linker rotates the null peaks back and links them in the same way, so the highest null chain on a chip measures the false-alarm level of that chip (Figures~\ref{fig:rates} and \ref{fig:nulls}). A chain counts as a candidate only if its comb exceeds both 10.2 and the chip's null maximum. Chains on known bad columns are listed separately.

\subsection{Candidate vetting} \label{sec:vet}

Each candidate goes through four checks before recovery in the other month:
\begin{itemize}
\item Skipped-night check: for every night the chain does not use, the pipeline predicts the position and rate, the S/N that an object of the chain's brightness should reach from the night's depth, and the weight coverage along the track, and it lists the peaks within 10 pixels. A real object shows peaks on well-covered nights where the expected S/N is well above 5. A noise chain uses only shallow or poorly covered nights. For example, chip S3 chain 0 predicts S/N 10 to 21 on five skipped nights with full coverage, and no peak appears there.
\item Cutouts: each night's exposures stacked along the motion and without motion (Figures~\ref{fig:b5jul} and \ref{fig:b5aug}). A real TNO shows a dot only in the moving stack, and no star sits under it.
\item Brightness: the nightly magnitudes of a chain agree within about 0.6\,mag.
\item Known objects: the JPL Small-Body Identification service lists the known asteroids near the positions.
\end{itemize}
A robust brightness filter after \citet{Smotherman2021} adds a fifth test. It drops fluxes more than $3\sigma_G$ from the median, where $\sigma_G = 0.7413$ times the interquartile range, and it keeps a track only if the remaining comb stays above the threshold and no single group of exposures carries more than half of the summed S/N. Section~\ref{sec:rejected} gives the result: the filter passes the measured groups of the five two-month TNOs but rejects none of the known false tracks, so it remains an aid rather than a cut.

\subsection{Recovery in the other month} \label{sec:recovery}

An orbit from one month predicts a band of positions in the other month, because a one-month arc leaves the distance uncertain. The pipeline stacks the other month's exposures along that band at 19 trial distances, and along control bands at fixed offsets on the same chip. An object counts as recovered when two or more nights reach S/N of 5 or more at one distance and offset, the combined S/N exceeds that of every control band, and the stack without motion shows no star at the position. A blind detection in the other month also counts. Section~\ref{sec:detections} states for each object how many clean nights of the other month carry the recovery.

\subsection{Completeness} \label{sec:completeness}

The pipeline plants 30 artificial objects at each of $r = 24$, 25, 25.5, and 26 on every chip. The objects follow two-body orbits, have a Moffat profile with $\beta = 3$ at each exposure's FWHM and zero point, and go into the raw exposures, so they pass through every step of the search. Following DEEP \citep{Bernardinelli2024}, a binomial maximum-likelihood fit of
\begin{equation}
\eta(m) = \frac{\eta_0}{1 + \exp\left[(m - m_{50})/w\right]}
\end{equation}
to the recovered fractions gives the maximum efficiency $\eta_0$, the 50\% completeness magnitude $m_{50}$, and the width $w$ for each chip (Table~\ref{tab:compl}, Figure~\ref{fig:eff}). Four planted magnitudes constrain $w$ poorly, and fits that reach the lower bound of $w = 0.05$ mark chips where the efficiency drops between two planted magnitudes.

\subsection{Astrometry, photometry, and orbits} \label{sec:astrom}

For each object and night, the pipeline splits the exposures into one, two, or three consecutive groups of equal size and stacks each group along the object's fitted motion. A fit to the stacked image gives the position and S/N of the group. A night contributes three positions if each group reaches S/N 4, two positions if each half reaches S/N 3, and none otherwise. A group is not used if the stack weight at the object falls below 0.2 of the median weight of its cutout, which happens next to masked bright stars. The time of each position is the median mid-exposure time of its group. An object enters the ADES file only with at least 3 nights, at least 6 positions, a reduced $\chi^2$ of 3 or less for a two-body fit to its positions, and no position more than $4\sigma$ from that fit.

\begin{figure}
\centering
\includegraphics[width=0.85\columnwidth]{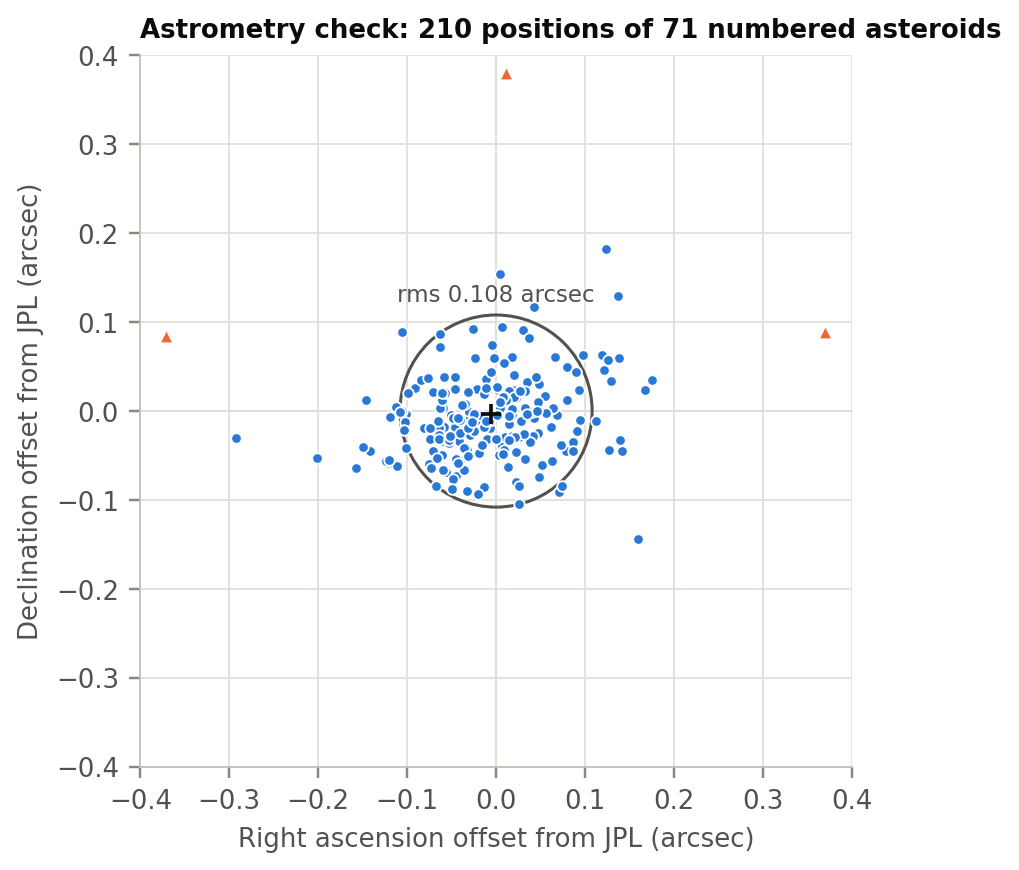}
\caption{Offsets from JPL ephemerides of 210 positions of 71 numbered asteroids on the chips of the first and extended searches, measured the same way as the TNO positions (stacks of three groups per night). The circle marks the rms of 0.108\,arcsec, and the cross marks the mean offset ($-0.006$\,arcsec in right ascension, $-0.004$\,arcsec in declination). Triangles: three positions off the plotted range (0.41 to 0.73\,arcsec), drawn at the edge in their direction; without them the rms is 0.085\,arcsec.\label{fig:astrometry}}
\end{figure}

The positions use the Community Pipeline WCS of one reference exposure per chip, corrected by its median offset from Gaia DR3 stars at the epoch of the exposure (0.01 to 0.16\,arcsec). As a check, the pipeline measures 101 positions of 35 numbered asteroids on the same chips in the same way. They agree with JPL ephemerides to 0.091\,arcsec rms (0.074\,arcsec in right ascension, 0.053\,arcsec in declination), with mean offsets of $+0.001$ and $-0.008$\,arcsec and a largest offset of 0.21\,arcsec. The same check on all chips of the first and extended searches gives 210 positions of 71 asteroids at 0.108\,arcsec rms (0.092\,arcsec in right ascension, 0.057\,arcsec in declination); three positions lie 0.41 to 0.73\,arcsec off, and the other 207 give 0.085\,arcsec rms. Figure~\ref{fig:astrometry} shows the offsets. The reported uncertainties add a floor of 0.074\,arcsec in right ascension and 0.053\,arcsec in declination from this check to the centroid error. One reference frame is worse: on chip S5 in August, the stars scatter by 0.22\,arcsec against Gaia, so the two August positions of B7 carry a floor of 0.22\,arcsec instead. The positions are in the Astrometry Data Exchange Standard (ADES) format of the MPC.

The magnitudes use the pipeline zero points, which are tied to Gaia DR3. In our stacks, the measured flux of a moving object falls short of its true flux, and the shortfall grows as the motion gets slower. Planted objects measure the loss as a function of rate: 0.41\,mag at 14 pixels per hour and faster, rising to 0.78\,mag at 4.5 pixels per hour. The magnitudes in Table~\ref{tab:objects} include this correction.

The pipeline fits each object's positions with a six-parameter two-body orbit in tangent-plane coordinates: position, rate of motion, geocentric distance, and its rate of change. The parameterization is similar to that of \citet{Bernstein2000}, who use inverse distance. A $\chi^2$ profile over geocentric distance gives the quoted ranges of heliocentric distance and inclination. As an independent check, as in \citet{Jongma2026}, Find\_Orb \citep{Gray2022} fits the 84 positions of the five two-month TNOs with its default least-squares method. Without a JPL planetary ephemeris file, Find\_Orb fits an unperturbed orbit; over a one-month arc the planets change the positions by far less than the uncertainties.

\section{Results} \label{sec:results}

Sections~\ref{sec:depth} to \ref{sec:sizes} describe the first search: 28 CCDs in 2021 July and 7 in 2021 August. Section~\ref{sec:extended} describes the extended search of the other CCDs and of the 2023 data, and Section~\ref{sec:rerun} the second search of 2021 July.

\subsection{Search area and depth} \label{sec:depth}

The July search covers 28 CCDs, about 1.3\,deg$^2$ before masking: 20 CCDs near the field center and then 8 CCDs at the northern edge of the S half (S20 and S25 to S31), the CCDs closest to the ecliptic. The blind August search covers 7 CCDs, chosen to recover the July candidates. In August we also stacked three more CCDs (S25, S26, and S29) along the predicted paths of B9 and B10. Their blind searches find no chains above the threshold, but the planted objects show that they are not deep enough to count: on S25, 22 of 30 are recovered at $r = 24$ and 10 of 30 at $r = 25$; on S26 (three nights) and S29 (four nights, one of them unusable), at most 3 of 30 at $r = 24$. We therefore use those three CCDs only for the forced checks of Section~\ref{sec:detections} and do not count them as search area.

Table~\ref{tab:compl} lists the completeness fits. In July, $m_{50}$ ranges from 24.98 to 25.52 with a median of 25.33 over 28 chips, and $\eta_0$ from 0.85 to 1.00. In August, $m_{50}$ ranges from 24.97 to 25.32 over 7 chips, and $\eta_0$ from 0.70 to 0.97. August reaches less deep because it has six shorter nights, and the last night holds only 22 exposures.

\begin{deluxetable}{llcccc}
\tablecaption{Completeness fits and null-search maxima per chip\label{tab:compl}}
\tablehead{\colhead{Chip} & \colhead{Run} & \colhead{$m_{50}$} & \colhead{$\eta_0$} & \colhead{$w$} & \colhead{Null max}}
\startdata
N2 & July & 25.19 & 1.00 & 0.16 & 10.71 \\
N3 & July & 25.38 & 1.00 & 0.21 & 9.96 \\
N4 & July & 25.33 & 0.92 & 0.18 & 9.82 \\
N5 & July & 25.42 & 0.97 & 0.21 & 9.55 \\
N6 & July & 25.52 & 0.98 & 0.05 & 9.58 \\
N7 & July & 25.46 & 0.96 & 0.17 & 10.34 \\
N10 & July & 25.32 & 0.96 & 0.18 & 9.68 \\
N11 & July & 25.52 & 0.90 & 0.05 & 9.83 \\
N12 & July & 25.43 & 0.95 & 0.18 & 9.62 \\
S2 & July & 25.11 & 0.94 & 0.26 & 10.61 \\
S3 & July & 25.22 & 1.00 & 0.19 & 10.06 \\
S4 & July & 25.12 & 1.00 & 0.16 & 9.85 \\
S5 & July & 25.36 & 0.96 & 0.17 & 13.62 \\
S6 & July & 25.51 & 1.00 & 0.05 & 9.51 \\
S7 & July & 25.48 & 0.85 & 0.05 & 9.79 \\
S9\tablenotemark{a} & July & 25.04 & 0.93 & 0.14 & 9.92 \\
S10 & July & 25.32 & 1.00 & 0.24 & 9.85 \\
S11 & July & 25.40 & 1.00 & 0.20 & 9.42 \\
S12 & July & 25.42 & 1.00 & 0.14 & 10.84 \\
S13 & July & 25.38 & 1.00 & 0.18 & 10.51 \\
S20 & July & 24.98 & 1.00 & 0.15 & 9.85 \\
S25 & July & 25.03 & 1.00 & 0.17 & 10.37 \\
S26 & July & 25.33 & 0.92 & 0.20 & 10.77 \\
S27 & July & 25.27 & 0.97 & 0.21 & 9.84 \\
S28 & July & 25.38 & 1.00 & 0.19 & 10.21 \\
S29 & July & 25.00 & 1.00 & 0.14 & 10.23 \\
S30 & July & 25.04 & 1.00 & 0.19 & \nodata \\
S31 & July & 25.32 & 0.96 & 0.18 & 12.81 \\
N2 & August & 25.05 & 0.94 & 0.17 & 9.30 \\
N5 & August & 25.32 & 0.89 & 0.16 & 9.15 \\
N8 & August & 24.97 & 0.77 & 0.05 & 10.75 \\
S3 & August & 24.98 & 0.97 & 0.05 & 9.24 \\
S4 & August & 25.09 & 0.70 & 0.17 & 9.22 \\
S5 & August & 25.27 & 0.87 & 0.21 & 12.04 \\
S10 & August & 25.16 & 0.73 & 0.22 & 9.30 \\
\enddata
\tablecomments{$m_{50}$: $r$ magnitude at 50\% of the maximum efficiency; $\eta_0$: maximum efficiency; $w$: width of the efficiency drop; null max: highest comb among the null chains on that chip. On S30 no null chain passes the linker, so its threshold is 10.2.}
\tablenotetext{a}{From the rerun of S9. In the first run, part of the S9 exposures failed to register; that run has null max 10.08.}
\end{deluxetable}

\begin{figure}
\centering
\includegraphics[width=\columnwidth]{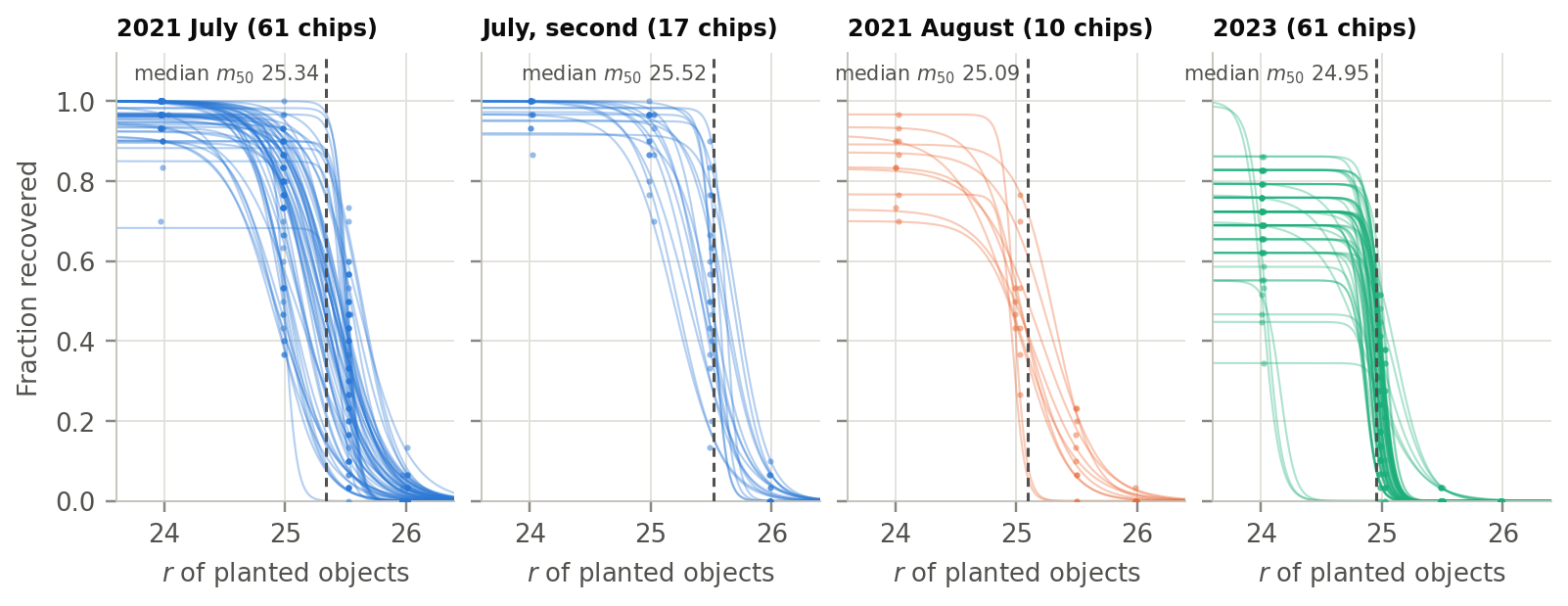}
\caption{Detection efficiency per chip from planted objects, with the fitted curves, for every chip with a planted-object run: 61 chips in 2021 July, \nPlant\ in 2021 July with the second subtraction (Section~\ref{sec:rerun}), 10 in 2021 August, and 61 in 2023. Dashed lines: the median $m_{50}$ of each panel, 25.34, \mFiftyNew, 25.09, and 24.95. The \nPlant\ chips of the second panel have a median of \mFiftyOld\ in the first. The 2023 curves level off at a maximum efficiency of 0.35 to 1.00. Table~\ref{tab:compl} lists the fits of the first search.\label{fig:eff}}
\end{figure}

\subsection{Detections} \label{sec:detections}

The July search of 28 chips finds 20 chains above the threshold on 13 chips. Nine are real moving objects. Two, chains 2 and 1 of chip N10, are the candidates B33 and B34 (Section~\ref{sec:rerun}). Nine fail the vetting (Section~\ref{sec:rejected}). The August search of 7 chips finds three chains above the threshold, and all three are TNOs: B1 and B5 again, and B6, whose July positions fall on chip N16, which the July search does not cover. Table~\ref{tab:objects} lists the ten objects in three groups:
\begin{itemize}
\item Two-month arcs (B1, B2, B4, B5, B6): each object appears in the other month on two or more nights, and its positions span July and August.
\item Recovered in August on fewer nights (B7, B9): B7 on one clean August night, B9 on two.
\item July only (B8, B10, B11): 3 to 5 nights within about one week. By August, B8 and B11 had moved off the imaged field, and B10 lay at a chip edge.
\end{itemize}
All ten pass the gates of the ADES file (Section~\ref{sec:astrom}), which holds 143 positions on 56 object-nights.

\begin{deluxetable*}{lllcccc}
\tablecaption{The ten objects of the first search\label{tab:objects}}
\tablehead{\colhead{Object} & \colhead{Found} & \colhead{Other month} & \colhead{Positions} & \colhead{$r$} & \colhead{$H_r$} & \colhead{$D$ (km)}}
\startdata
\multicolumn{7}{l}{\textit{Two-month arcs}} \\
B1 & S4, July, comb 19.9 & blind chain on N2, comb 17.2 & 19 (5 + 3) & 24.81 & 9.9 & 38 \\
B2 & S4, July, comb 15.0 & peaks on the predicted track, S3 & 12 (3 + 2) & 25.09 & 8.7 & 68 \\
B4 & N6, July, comb 16.9 & forced stacks on N5, 10.8 & 12 (4 + 1) & 25.15 & 8.6 & 71 \\
B5 & N10, July, comb 49.9 & blind chain and forced stacks on N8, 30.0 & 26 (6 + 4) & 23.87 & 7.5 & 117 \\
B6 & N8, August, comb 80.5 & forced stacks on N16, 40.8 & 15 (2 + 3) & 22.61 & 7.5 & 116 \\
\hline
\multicolumn{7}{l}{\textit{Recovered in August on one or two nights}} \\
B7 & S7, July, comb 23.7 & forced stacks on S5, 10.3; one clean night & 11 (4 + 1) & 25.04 & 9.8 & 41 \\
B9 & S26, July, comb 22.1 & forced stacks on S25, 12.2; two nights & 17 (4 + 2) & 24.46 & 7.8 & 101 \\
\hline
\multicolumn{7}{l}{\textit{July only, arcs of about one week}} \\
B8 & S25, July, comb 25.3 & none: off the imaged field & 8 (3 + 0) & 23.87 & 8.3\tablenotemark{a} & 78\tablenotemark{a} \\
B10 & S27, July, comb 19.9 & not found; see text & 10 (4 + 0) & 24.39 & 9.1\tablenotemark{a} & 55\tablenotemark{a} \\
B11 & S20, July, comb 30.4 & none: off the imaged field & 13 (5 + 0) & 23.98 & 9.0\tablenotemark{a} & 58\tablenotemark{a} \\
\enddata
\tablecomments{Found: chip and month of the blind detection, with its comb. Other month: how the other month's images recover the object. Positions: positions in the ADES file and their nights (July + August). $r$: median magnitude of the ADES positions, corrected for the flux loss of Section~\ref{sec:astrom}. $H_r$: absolute magnitude from $r$ and the heliocentric and geocentric distances of Table~\ref{tab:orbits}, without a phase correction. $D$: diameter for a geometric albedo of 0.1 and an assumed $V - r = 0.3$; an albedo of 0.05 makes it 41\% larger, and an albedo of 0.15 makes it 18\% smaller.}
\tablenotetext{a}{At the distance of the July-only two-body fit, which a one-week arc constrains poorly. At the far end of the linker's distance range (Table~\ref{tab:orbits}), $D$ for an albedo of 0.1 is 137, 179, and 169\,km for B8, B10, and B11.}
\end{deluxetable*}

\begin{figure*}
\centering
\includegraphics[width=\textwidth]{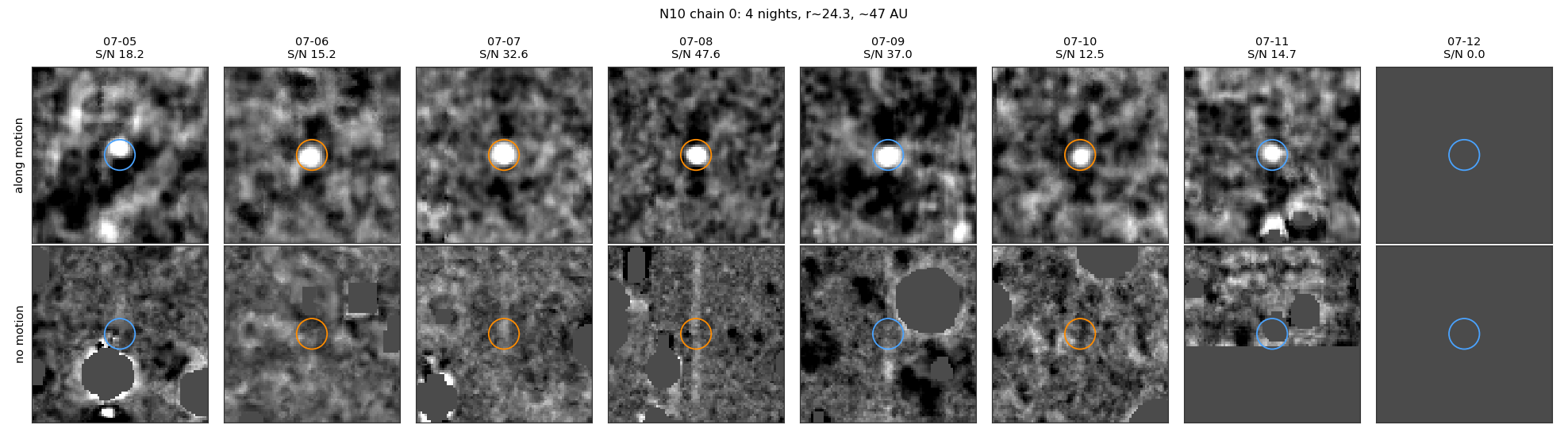}
\caption{Object B5 (chip N10 chain 0) in July 2021. Top row: each night's exposures stacked along the object's motion. Bottom row: the same exposures stacked without motion, where stars stay sharp. Circles mark the predicted position; orange marks the nights in the detected chain. The labels give the pipeline's uncorrected magnitude and the distance of the July-only fit. July 12 has no coverage at this position.\label{fig:b5jul}}
\end{figure*}

\begin{figure*}
\centering
\includegraphics[width=\textwidth]{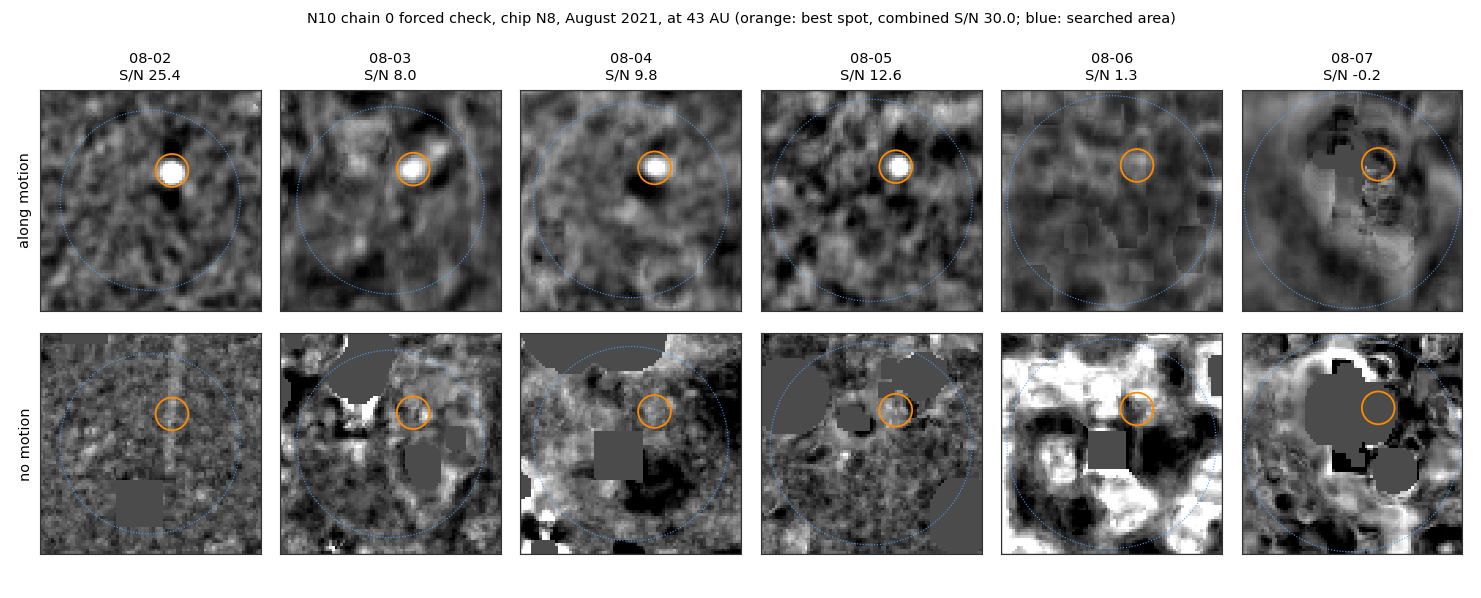}
\caption{Object B5 in August 2021, chip N8, stacked along the motion that the July orbit predicts at 43\,au. Orange: best position, combined S/N 30.0. Dotted blue: the searched area. August 6 and 7 are too shallow to show the object. The panel S/N values come from the first forced run; the text quotes the final forced stacks.\label{fig:b5aug}}
\end{figure*}

The objects in detail:
\begin{itemize}
\item B1: The July chain on S4 uses five nights. The August search finds B1 again on its own, as chain 0 of chip N2 on four nights (August 2, 4, 5, and 6).
\item B2: The July chain on S4 uses July 8, 9, and 11; a stack of $r$ and $z$ exposures also shows it on July 10. In August, only two nights reach S/N 5 on chip S3, so the linker, which needs three nights, finds no chain. Peaks on the track that the July orbit predicts appear on August 2 (S/N 7.9) and August 5 (S/N 5.3), 1.5 and 1.8\,arcsec from the track, with rates that match the prediction. The same test at about 18,900 shifted positions on the chip finds no pair of peaks as strong (summed S/N 13.2).
\item B4: The July chain on N6 uses July 5, 8, and 9, and dots also show on July 6 and 11. Forced stacks on chip N5 in August reach S/N 4.9, 4.5, 5.7, and 8.0 on August 2 to 5, a combined 10.8 against a maximum of 9.2 for the control bands. Only August 4 passes the gates of the ADES file.
\item B5: The July chain on N10 uses four nights, and dots show on three more. In August, B5 is chain 0 of the blind search of chip N8, and forced stacks reach S/N 26.8, 8.2, 10.3, and 14.6 on August 2 to 5, a combined 30.0 against a maximum of 10.7 for seven control bands (Figures~\ref{fig:b5jul} and \ref{fig:b5aug}). B1 and B5 are the two objects that blind searches detect in both months.
\item B6: The brightest object. The blind August search finds it on chip N8 on August 2, 3, and 4 (comb 80.5). Forced stacks on chip N16 recover it on July 5 and 6 at S/N 39.8 and 35.4, a combined 40.8 against a maximum of 6.2 for the control bands, with no star at the position.
\item B7: The July chain on S7 uses five nights, and seven of the eight July nights show a dot. In August, forced stacks on chip S5 at 32.8\,au reach a combined 10.3 against a maximum of 4.8 for three control bands, but only August 2 is clean (S/N 11, 0.95\,arcsec from the July-only orbit). August 3 to 5 fall on crowded star residuals, and August 6 and 7 are too shallow. The recovery therefore rests on one night, and the reference frame of that chip is the weakest of the search (Section~\ref{sec:astrom}).
\item B9: The July chain on S26 uses five nights (July 7 to 11). In August, forced stacks on chip S25 at 46\,au reach S/N 10.2 on August 2 and 8.5 on August 4, a combined 12.2 against a maximum of 9.2 for twelve control bands. The August position lies 9 to 11\,arcsec from the prediction of the July-only orbit, as expected from the one-week arc. August 5 falls at the chip edge, and August 6 and 7 are off the chip. With the August nights, the orbit fit gives 46.8\,au.
\item B8: The July chain on S25 uses July 5, 6, and 7, and forced stacks show it on July 8 and 9 at S/N 32 and 17, with no star at the position. After July 9 it leaves the chip at the edge of the mosaic, and in August its predicted positions lie off the imaged field.
\item B10: The July chain on S27 uses July 7, 8, and 12. The linker gives a geocentric distance of 41 to 61\,au, while the two-body fit to the ten ADES positions gives 34.3\,au. A one-week arc constrains the distance poorly, so neither value is firm. In August, a forced search on chip S29 tests distances below about 36\,au, and it finds nothing: combined S/N 3.6, below all twelve control bands. The fitted 34\,au therefore lies inside the range that the August data exclude. If B10 is real, it lies beyond about 36\,au, where its August path falls on chip S26 or at a chip edge; on S26 the path crosses the chip on fewer than two nights, so no forced measurement was possible, and between about 41 and 57\,au the expected August S/N is only 1 to 4.6. We list B10 as a July-only candidate.
\item B11: The July chain on S20 uses July 7 to 10, and the ADES file holds positions from July 5 to 9. One position on July 6 lies 0.85\,arcsec ($3.3\sigma$) from the orbit fit, inside the $4\sigma$ gate. In August, B11 lies west of the imaged field.
\end{itemize}

\subsection{Rejected candidates and false alarms} \label{sec:rejected}

\begin{figure*}
\centering
\includegraphics[width=0.88\textwidth]{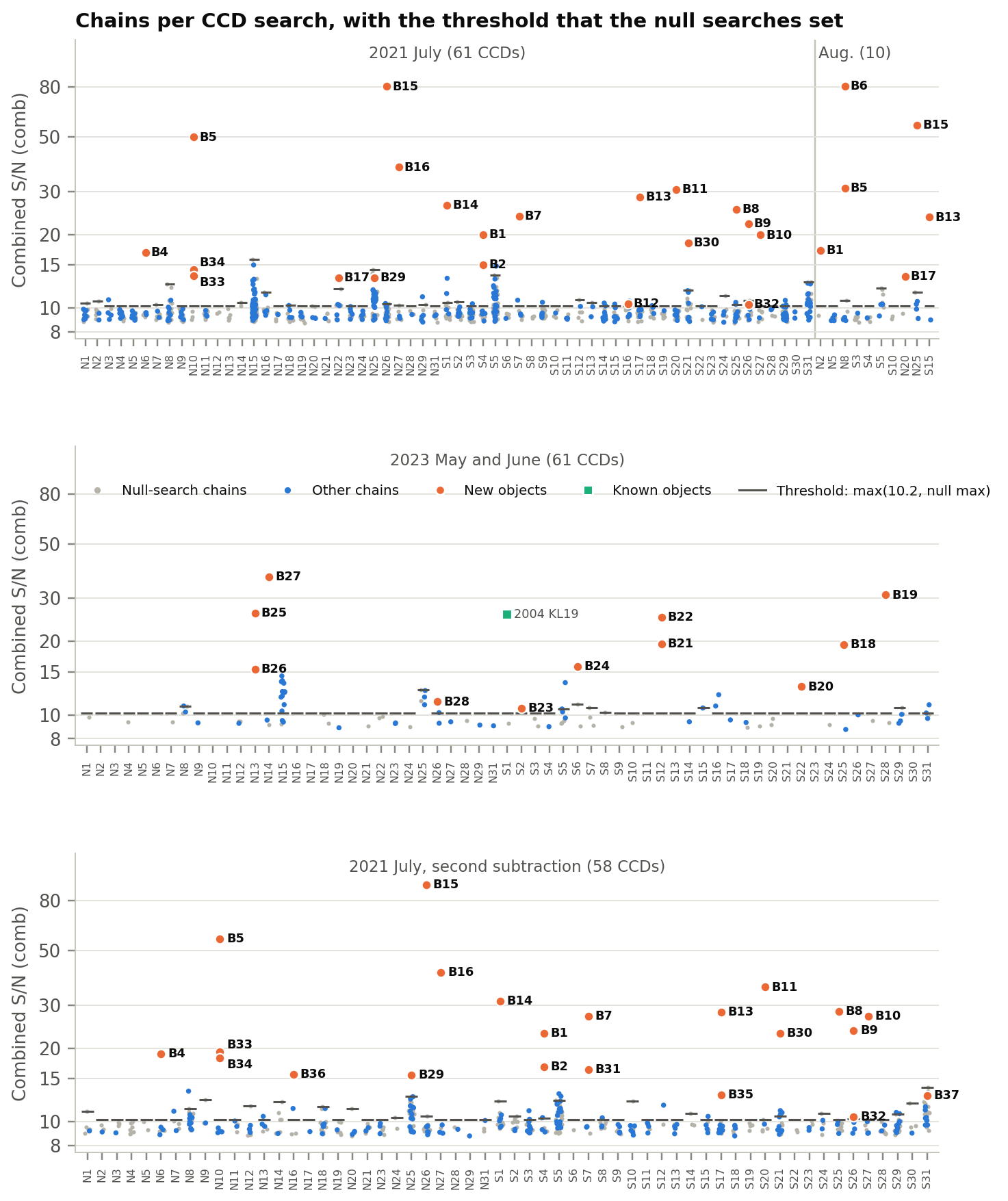}
\caption{Combined S/N (comb) of every chain on every CCD search, on a logarithmic scale. Top: 61 CCDs in 2021 July and 10 in 2021 August. Middle: 61 CCDs in 2023. Bottom: the \nRerun\ CCDs of 2021 July with the second subtraction (Section~\ref{sec:rerun}). Gray: chains from the null searches. Blue: other chains from the TNO search, including the rejected candidates. Orange: the blind chains of the objects of this paper; in the top panel, these include the earlier chains of B29, B30, B32, B33, and B34, and in the bottom panel, B37 lies below its threshold. Green square: the known object 2004 KL19, which the 2023 search of S1 finds. Bars: each search's threshold, the larger of 10.2 and the null maximum. Over the 132 searches of the top and middle panels, the null maximum exceeds 10.2 on 38 and reaches 15.8 on N15 in July.\label{fig:nulls}}
\end{figure*}

Nine July candidates fail the vetting:
\begin{itemize}
\item Chip S5 chain 1: no counterpart in the August images of chip S10, where its orbit predicts it.
\item Chips N3, S3, and S9, chain 0 of each, and chip S29 chains 0 and 1: the skipped-night check shows no peaks on deep, well-covered nights where these chains predict S/N well above 5.
\item Chip S25 chains 1 and 2: nightly magnitudes spread by 0.8 and 1.5\,mag, and forced stacks on the skipped nights show no consistent signal.
\item Chip S7 chain 1: the cutouts show residuals of a bright star. This track lies $8\arcmin$ from B31, which the second search finds on the same chip.
\end{itemize}
Over the 35 chip searches (28 in July and 7 in August), the null maxima range from 9.15 to 13.62 with a median of 9.85; on S30 no null chain passes the linker. On 13 of the 35 searches, the null maximum exceeds 10.2 and sets the threshold; chip S5 in July has the highest, 13.62. Figure~\ref{fig:nulls} shows every chain against its chip's threshold: the ten objects stand well above it, and the rejected candidates sit just above it.

\begin{figure*}
\centering
\includegraphics[width=0.9\textwidth]{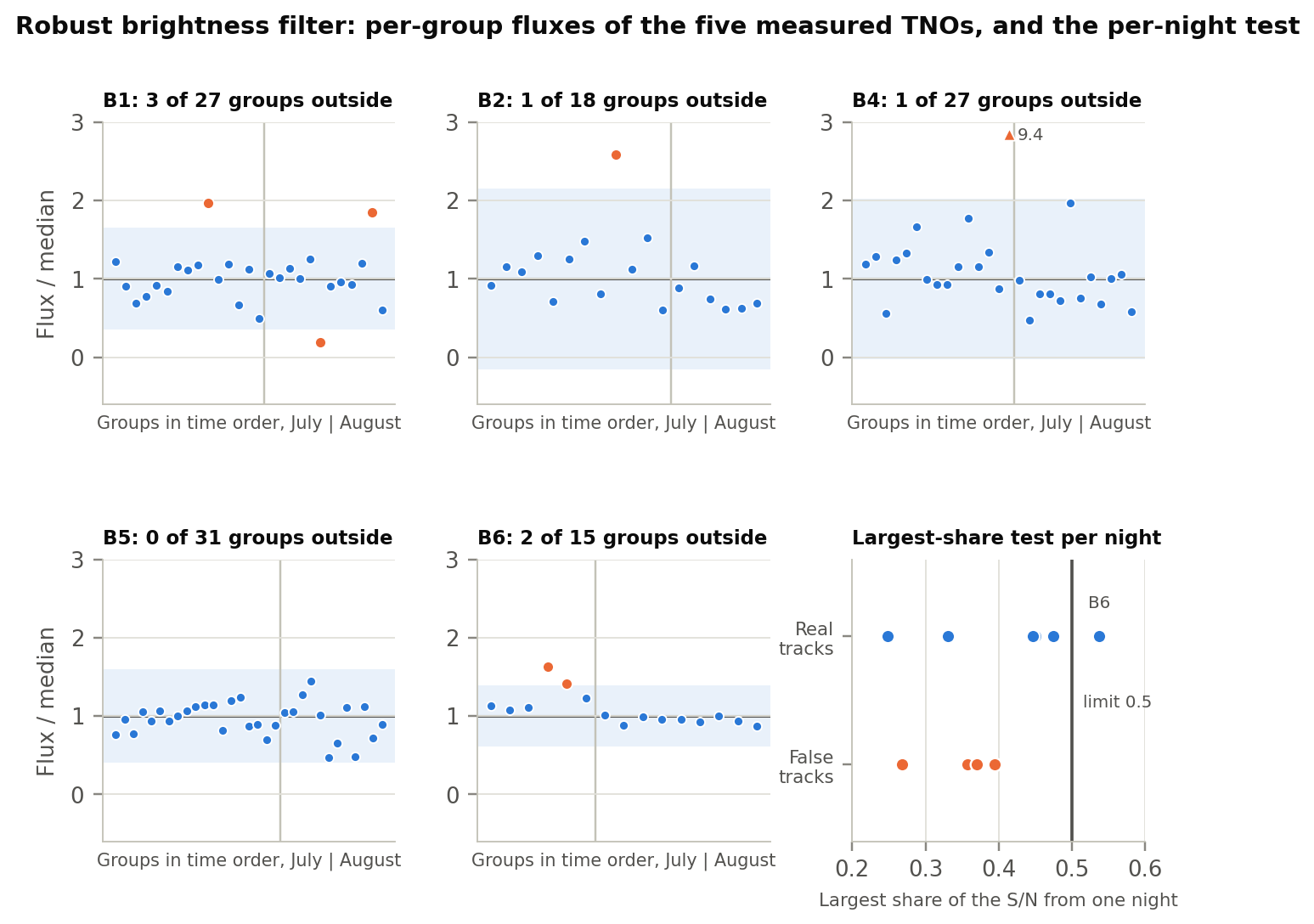}
\caption{The robust brightness filter. Five panels: the flux of each group of exposures of B1, B2, B4, B5, and B6, divided by the object's median, in time order (July, then August). Shaded band: the median plus or minus $3\sigma_G$. Orange: groups outside the band. The triangle marks a value above the plotted range: B4 on July 11, a group next to a masked bright star that the astrometry also leaves out. Last panel: the largest share of a chain's S/N on any one night, for the six real tracks and the four known false tracks; a limit of 0.5 would reject B6 and none of the false tracks.\label{fig:brightness}}
\end{figure*}

The robust brightness filter (Section~\ref{sec:vet}) was tested on the first 27 chip searches. It passes the measured groups of the five two-month TNOs (15 to 31 groups each; Figure~\ref{fig:brightness}). It rejects none of the four known false tracks with nightly values (N3, S3, and S9 chain 0, and S7 chain 1), and none of the 33 null chains above 10.2 in that test. These chains spread their S/N evenly over three or four nights, at 5 to 9 per night. With three nights, no value can lie more than $3\sigma_G$ from the median, so a filter of this kind cannot act on them; and the quarter-night test of Section~\ref{sec:sas} already removes detections that one part of a night dominates. Applied per night, the filter's share test also rejects a real object: B6 gets 54\% of its S/N from its deepest night. The skipped-night check and the cutouts remain the tests that reject false tracks in this field.

\subsection{Orbits} \label{sec:orbits}

\begin{figure*}
\centering
\includegraphics[width=0.9\textwidth]{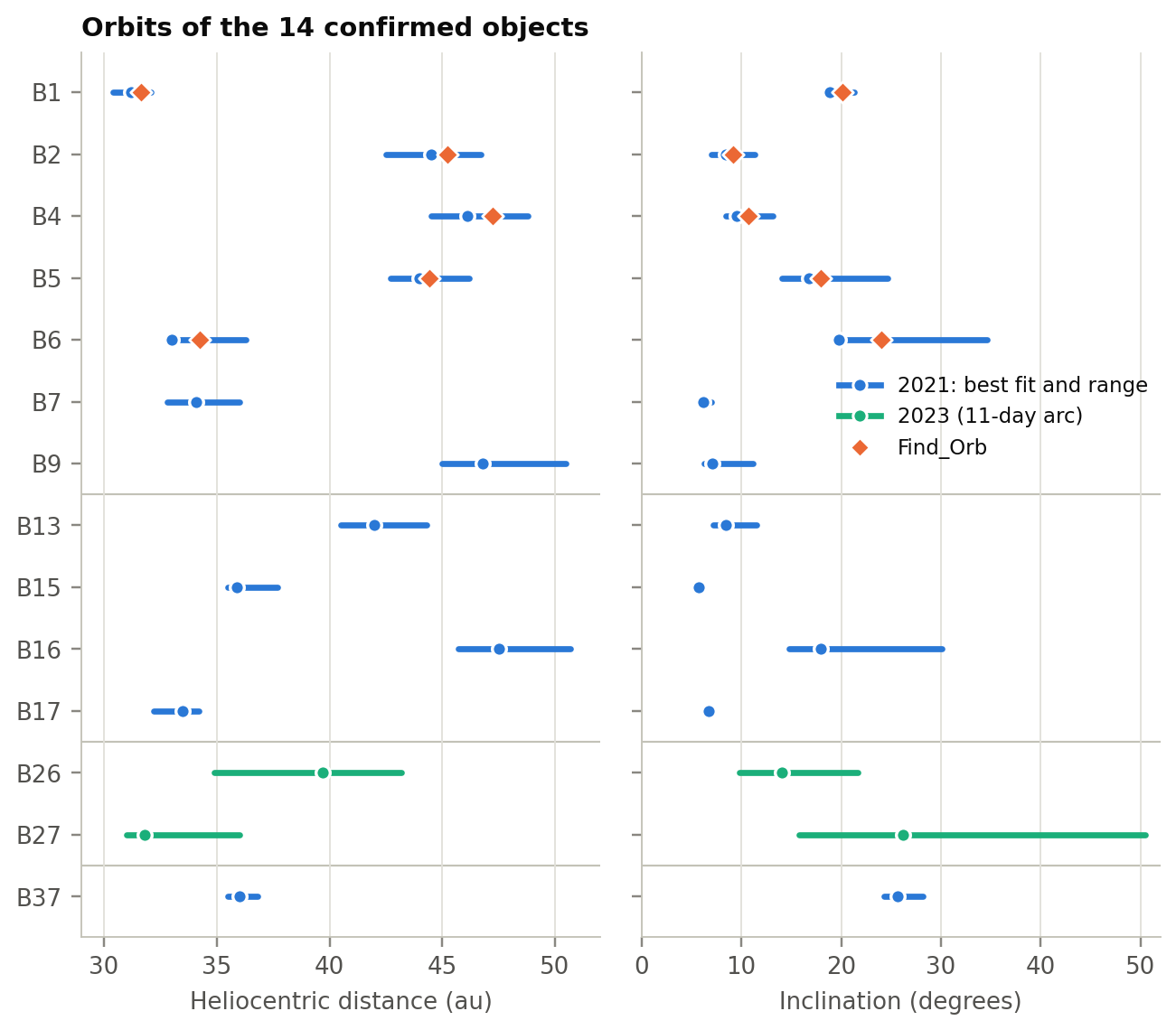}
\caption{Heliocentric distance (left) and inclination (right) of the 14 confirmed objects, with the values of Table~\ref{tab:confirmed}. Blue: 2021 objects, best fit (dot) and quoted range (bar); the lines separate the groups of Table~\ref{tab:confirmed}. Green: the 2023 objects, from an 11-day arc. Orange: Find\_Orb's fit for the five two-month TNOs of the first search. For B6, the fitted point lies just outside its profile range (Section~\ref{sec:orbits}). The \nCand\ single-run candidates are not shown.\label{fig:orbits}}
\end{figure*}

A one-month arc constrains distance and inclination well, but it leaves the semimajor axis and eccentricity open; a one-week arc constrains even the distance poorly. Table~\ref{tab:orbits} and Figure~\ref{fig:orbits} compare the pipeline's orbits with Find\_Orb for the five two-month TNOs. Find\_Orb's distances and inclinations fall inside the pipeline's quoted ranges for all five, with rms residuals of 0.086 to 0.115\,arcsec, close to the 0.091\,arcsec of the asteroid check. The differences all have the same sign: Find\_Orb places the objects 0.4 to 1.3\,au farther, at inclinations 0.8 to 4.3 degrees higher. The two fits use different inputs: the pipeline fits nightly chain positions with its own weights, while Find\_Orb fits the 84 group positions with their ADES uncertainties. Over a one-month arc, distance, inclination, semimajor axis, and eccentricity remain correlated, and the pipeline's best fits for B1 and B2 reach unbound eccentricities above 1, while Find\_Orb's fits stay bound. Find\_Orb's uncertainties on semimajor axis and eccentricity are as large as the values, and it gives none for B6. A two-body fit to the positions of each of the ten objects in the ADES file gives reduced $\chi^2$ of 0.49 to 1.65.

For B6, the six-parameter fit stopped at $\chi^2 = 17.1$, while the distance profile reaches a lower minimum ($\chi^2 = 13.7$). The fitted point (33.0\,au, $19\fdg8$) therefore lies just outside the profile range, and the profile range, 33.1 to 36.3\,au and $20\fdg1$ to $34\fdg6$, is the better estimate. Find\_Orb's values for B6 (34.3\,au, $24\fdg1$) fall inside it.

\begin{deluxetable*}{lccccccc}
\tablecaption{Orbits from the pipeline and from Find\_Orb (FO)\label{tab:orbits}}
\tablehead{\colhead{Object} & \colhead{$r$ (au)} & \colhead{$r$, FO} & \colhead{$i$ (deg)} & \colhead{$i$, FO} & \colhead{$a$, FO (au)} & \colhead{$e$, FO} & \colhead{rms, FO (arcsec)}}
\startdata
B1 & 31.2 (30.4 to 32.1) & 31.7 & 18.9 (18.4 to 21.3) & 20.2 & $71 \pm 73$ & $0.63 \pm 0.47$ & 0.101 \\
B2 & 44.5 (42.5 to 46.7) & 45.2 & 8.4 (7.0 to 11.3) & 9.2 & $47 \pm 5$ & $0.05 \pm 0.62$ & 0.107 \\
B4 & 46.1 (44.5 to 48.8) & 47.2 & 9.5 (8.4 to 13.2) & 10.7 & $59 \pm 102$ & $0.63 \pm 0.94$ & 0.115 \\
B5 & 44.0 (42.7 to 46.2) & 44.4 & 16.8 (14.1 to 24.7) & 18.0 & $51 \pm 20$ & $0.48 \pm 0.36$ & 0.086 \\
B6 & 33.0\tablenotemark{a} (33.1 to 36.3) & 34.3 & 19.8\tablenotemark{a} (20.1 to 34.6) & 24.1 & 143 & 0.88 & 0.092 \\
\hline
B7 & 34.1 (32.8 to 36.0) & \nodata & 6.2 (5.9 to 7.0) & \nodata & \nodata & \nodata & \nodata \\
B9 & 46.8 (45.0 to 50.5) & \nodata & 7.1 (6.3 to 11.2) & \nodata & \nodata & \nodata & \nodata \\
\hline
B8 & 36.2\tablenotemark{b} (31 to 49) & \nodata & 8.5\tablenotemark{b} & \nodata & \nodata & \nodata & \nodata \\
B10 & 34.3\tablenotemark{b,c} (42 to 62) & \nodata & 5.5\tablenotemark{b} & \nodata & \nodata & \nodata & \nodata \\
B11 & 32.1\tablenotemark{b} (36 to 55) & \nodata & 7.1\tablenotemark{b} & \nodata & \nodata & \nodata & \nodata \\
\enddata
\tablecomments{$r$: heliocentric distance at the pipeline's reference time (2021 July 8 or 9; for B6, August 3), with the range from the $\chi^2$ profile. $i$: inclination to the ecliptic, with the range. $a$ and $e$: Find\_Orb's semimajor axis and eccentricity with their uncertainties. rms: Find\_Orb's residuals. Find\_Orb was run only on the five two-month TNOs.}
\tablenotetext{a}{Fitted point; it lies outside the profile range because the fit stopped above the profile minimum (Section~\ref{sec:orbits}).}
\tablenotetext{b}{July only. Value: two-body fit to the ADES positions. Range in parentheses: the linker's range of geocentric distance plus 1\,au. The two disagree for B10 and B11, and neither is firm.}
\tablenotetext{c}{Inside the range that the August search on chip S29 excludes (below about 36\,au; Section~\ref{sec:detections}).}
\end{deluxetable*}

The five two-month TNOs and B7 and B9 lie at 31 to 47\,au, inside the range of the main Kuiper belt and its inner edge. B2, B4, B5, and B9 sit at 44 to 47\,au, where the classical Kuiper belt holds most known objects. B1, B6, and B7 sit at 31 to 36\,au, between the orbit of Neptune and the main belt. Objects at these distances may be on eccentric orbits near perihelion, for example in a mean-motion resonance with Neptune such as the 3:2 resonance of the plutinos, but a one-month arc cannot tell. A second opposition decides. The July-only objects lie somewhere between about 31 and 62\,au.

\subsection{Sizes} \label{sec:sizes}

The absolute magnitudes $H_r$ of the seven objects with August positions range from 7.5 to 9.9 (Table~\ref{tab:objects}). For a geometric albedo of 0.1 and $V - r = 0.3$, the diameters range from about 38 to 117\,km; for albedos of 0.05 to 0.15, from about 31 to 165\,km. B5 and B6, at $H_r = 7.5$, are the largest. The sizes of B8, B10, and B11 depend on their poorly known distances: 55 to 78\,km at the distances of the two-body fits and an albedo of 0.1, and up to about 180\,km at the far end of the linker ranges. All sizes rest on one band, an assumed color, and an assumed albedo.

\subsection{Extended search of 2021 and 2023} \label{sec:extended}

After the first search, the same pipeline, with the same thresholds and vetting, searched the other 33 CCDs of 2021 July, so 61 of the 62 CCDs in all, and 61 CCDs on the six nights of 2023. Three more August CCDs (N20, N25, and S15) were searched to recover the new July objects. Planted objects show that the 2023 search reaches less deep than 2021 July: of 29 planted objects per chip, 10 to 25 are recovered at $r = 24$, 0 to 15 at $r = 25$, and none at $r = 26$. The 2023 nights form two groups, May 30 to June 1 and June 8 to 10, so a 2023 object has an arc of at most 11 days. Over the extended search, the null maxima reach up to 15.8 (Figure~\ref{fig:nulls}). As a further test, the same pipeline searched 57 CCDs of a different DECam field near the ecliptic (NOIRLab program 2015A-0062, 189 exposures of 300\,s in $r$, 2015 May 29 to June 2). Planted objects there are recovered at 22 of 30 at $r = 23$ and none at $r = 24$. The search finds only two known TNOs, 2026~GZ25 and 2026~HB20, eleven years before their discovery observations, and no new object.

The extended search adds 17 objects, B12 to B28; B3, an early July candidate, was dropped after vetting and its label is not reused. Chain~0 on the July CCD S21 is the candidate B30 (Section~\ref{sec:rerun}). Vetting rejects 11 other chains: six chain~0 tracks on the July CCDs S14, S15, S16, S18, N18, and N29, chain~1 on N26, and four tracks on the 2023 CCDs S5, S16, S31, and N8, through skipped nights, a spread of nightly magnitudes, chip edges, or bad columns. Six new objects are confirmed:
\begin{itemize}
\item B13: The July chain on S17 uses four nights. The blind August search finds it again on chip S15 on August 2 to 5, and forced stacks reach a combined S/N of 21.6 against a maximum of 7.0 for the control bands. One August night (August 3) is left out of the ADES file, because one of its positions lies $4.6\sigma$ from the orbit fit.
\item B15: The July chain on N26 uses five nights. The blind August search of chip N25 finds it as chain 0 (comb 55.8), and forced stacks reach a combined 65.0 against a maximum of 12.0 for the control bands.
\item B16: The July chain on N27 uses six nights. Forced stacks on chip N25 in August reach a combined 13.7 against a maximum of 9.9 for the control bands, with S/N 6.5 and 13.5 on August 4 and 5. Only August 5 passes the gates of the ADES file, so B16, like B7, rests on one August night in that file.
\item B17: The July chain on N22 uses four nights. The blind August search of chip N20 finds it on August 2 to 5 at the predicted position, and forced stacks reach a combined 11.6 against a maximum of 8.0 for seven control bands.
\item B26: The 2023 chain 1 on N13 uses May 30 to June 1. Forced stacks on chip N12 on June 8 to 10 reach S/N 8.5, 8.2, and 11.7, a combined 16.6 against a maximum of 5.0 for nine control bands.
\item B27: The 2023 chain 0 on N14 shows the object on May 31, June 1, and June 8 to 10 at S/N 25, 22, 36, 25, and 12. Its track crosses most of the chip, so no control bands fit beside it.
\end{itemize}
For B26 and B27, a free two-body fit to the 11-day arc prefers an unbound orbit, because the arc cannot separate distance from eccentricity. For B27, bound orbits with eccentricity of 0.5 or less fit only at geocentric distances of about 30 to 35\,au. All six pass the gates of the ADES file (Section~\ref{sec:astrom}), with reduced $\chi^2$ of 0.32 to 0.84 and no position more than $2.0\sigma$ from the fit. The file holds 111 positions on 41 object-nights. The JPL Small-Body Identification service lists no known object within 24\,arcsec of any position. Table~\ref{tab:confirmed} lists all 14 confirmed objects of the paper, including B37 from the second search (Section~\ref{sec:rerun}).

\begin{deluxetable*}{lllcccccc}
\tabletypesize{\footnotesize}
\tablecaption{The 14 confirmed objects\label{tab:confirmed}}
\tablehead{\colhead{Object} & \colhead{Found} & \colhead{Second run} & \colhead{Positions} & \colhead{$r$} & \colhead{$r_\mathrm{helio}$ (au)} & \colhead{$i$ (deg)} & \colhead{$H_r$} & \colhead{$D$ (km)}}
\startdata
\multicolumn{9}{l}{\textit{First search, 2021}} \\
B1 & S4, July & blind chain on N2 & 19 (5 + 3) & 24.81 & 31.2 (30.4 to 32.1) & 18.9 (18.4 to 21.3) & 9.9 & 38 \\
B2 & S4, July & peaks on the track, S3 & 12 (3 + 2) & 25.09 & 44.5 (42.5 to 46.7) & 8.4 (7.0 to 11.3) & 8.7 & 68 \\
B4 & N6, July & forced stacks on N5 & 12 (4 + 1) & 25.15 & 46.1 (44.5 to 48.8) & 9.5 (8.4 to 13.2) & 8.6 & 71 \\
B5 & N10, July & blind chain on N8 & 26 (6 + 4) & 23.87 & 44.0 (42.7 to 46.2) & 16.8 (14.1 to 24.7) & 7.5 & 117 \\
B6 & N8, August & forced stacks on N16 & 15 (2 + 3) & 22.61 & 33.0\tablenotemark{a} (33.1 to 36.3) & 19.8\tablenotemark{a} (20.1 to 34.6) & 7.5 & 116 \\
B7 & S7, July & forced stacks on S5 & 11 (4 + 1) & 25.04 & 34.1 (32.8 to 36.0) & 6.2 (5.9 to 7.0) & 9.8 & 41 \\
B9 & S26, July & forced stacks on S25 & 17 (4 + 2) & 24.46 & 46.8 (45.0 to 50.5) & 7.1 (6.3 to 11.2) & 7.8 & 101 \\
\hline
\multicolumn{9}{l}{\textit{Extended search, 2021}} \\
B13 & S17, July & blind chain on S15 & 20 (4 + 3) & 24.59 & 42.0 (40.5 to 44.3) & 8.4 (7.2 to 11.5) & 8.4 & 76 \\
B15 & N26, July & blind chain on N25 & 25 (5 + 4) & 23.24 & 35.9 (35.5 to 37.7) & 5.7 (5.7 to 6.1) & 7.7 & 103 \\
B16 & N27, July & forced stacks on N25 & 20 (6 + 1) & 24.32 & 47.5 (45.7 to 50.7) & 18.0 (14.8 to 30.1) & 7.6 & 111 \\
B17 & N22, July & blind chain on N20 & 19 (4 + 4) & 25.22 & 33.5 (32.2 to 34.2) & 6.7 (6.4 to 7.0) & 10.0 & 36 \\
\hline
\multicolumn{9}{l}{\textit{Extended search, 2023}} \\
B26 & N13, 2023 & forced stacks on N12 & 13 (2 + 3) & 24.55 & 39.7\tablenotemark{b} (34.9 to 43.2) & 14.1\tablenotemark{b} (9.8 to 21.7) & 8.6 & 70 \\
B27 & N14, 2023 & same chain, same chip & 14 (2 + 3) & 23.03 & 31.8\tablenotemark{b} (31 to 36) & 26.2\tablenotemark{b} (15.8 to 50.5) & 8.1 & 89 \\
\hline
\multicolumn{9}{l}{\textit{Second search, 2021}} \\
B37 & S31, July\tablenotemark{c} & forced stacks on S29 & \nodata\ (3 + 4) & 25.68\tablenotemark{c} & 36.0\tablenotemark{c} (35.5 to 36.8) & 25.7\tablenotemark{c} (24.3 to 28.2) & \nodata & \nodata \\
\enddata
\tablecomments{Found: chip and run of the blind detection. Second run: how the other run recovers the object (for 2023, June 8 to 10). Positions: positions in the ADES files and their nights in the first and second run (for 2023, May 30 to June 1 and June 8 to 10). $r$: median magnitude of the ADES positions, corrected for the flux loss of Section~\ref{sec:astrom}. $r_\mathrm{helio}$ and $i$: heliocentric distance and inclination, with the range from the $\chi^2$ profile; for the first search, the pipeline fit of Table~\ref{tab:orbits}, and for the extended search, a two-body fit to the ADES positions. $H_r$ and $D$: as in Table~\ref{tab:objects}, for a geometric albedo of 0.1.}
\tablenotetext{a}{Fitted point outside the profile range (Section~\ref{sec:orbits}).}
\tablenotetext{b}{From an 11-day arc. The free fit is unbound; for B27, the range in parentheses for $r_\mathrm{helio}$ comes from bound orbits with eccentricity of 0.5 or less, and the range for $i$ from the free fit.}
\tablenotetext{c}{Found by hand below the threshold of its CCD (Section~\ref{sec:rerun}). Its positions are not in the ADES files; the nights are those of the July chain and the August stacks. $r$ is the measured magnitude without the flux-loss correction, which we measured only for the first subtraction, so $H_r$ and $D$ are not given. $r_\mathrm{helio}$ and $i$ come from a fit to the seven nightly positions that disfavors eccentricities above 0.4; with eccentricities up to 0.9, the ranges are 35.0 to 36.8\,au and $22\fdg8$ to $28\fdg5$.}
\end{deluxetable*}

The other \nCand\ objects are candidates (Table~\ref{tab:candidates}): B8, B10, and B11 from the first search, two from the extended 2021 search, nine from 2023, and eight from the second search of 2021 July (B29 to B36, Section~\ref{sec:rerun}). Each is one chain from one run, and no independent test has confirmed it yet. B12 and B14 are seen only in July: in August, B14 lies off the imaged field, and the August stacks of S15 along the path of B12 reach an expected S/N of only 2 to 4. With the second subtraction, those stacks reach a combined S/N of 5.2 where 9.5 is expected, and 2 of 11 control bands reach more. The 2023 candidates lie outside the area that the 2021 mosaic covers, so the 2021 images cannot test them. B28 is the weakest: forced stacks on its three skipped nights give a combined S/N of 4.8, where its brightness predicts 8.3. The ADES files hold positions of 18 of them (Table~\ref{tab:candidates}); B12, B28, B31, and B32 have none. For B14 and B18 to B25, two-body fits give heliocentric distances of 29 to 41\,au and inclinations of $4\arcdeg$ to $16\arcdeg$.

\begin{deluxetable*}{llclcccc}
\tablecaption{Candidates from a single run\label{tab:candidates}}
\tablehead{\colhead{Object} & \colhead{Found} & \colhead{Nights} & \colhead{Dates} & \colhead{Positions} & \colhead{$r$, measured} & \colhead{$\Delta$ (au)} & \colhead{RA, Dec (deg)}}
\startdata
B8 & S25 chain 0, 2021 & 3 & July 5 to 7 & 8 & 24.23 & 30 to 48 & 276.56, $-27.55$ \\
B10 & S27 chain 0, 2021 & 3 & July 7, 8, 12 & 10 & 24.98 & 41 to 61 & 277.44, $-27.49$ \\
B11 & S20 chain 0, 2021 & 4 & July 7 to 10 & 13 & 24.46 & 35 to 54 & 276.53, $-27.67$ \\
B12 & S16 chain 1, 2021 & 3 & July 7 to 9 & 0 & 26.2 & 44 to 63 & 276.99, $-27.85$ \\
B14 & S1 chain 0, 2021 & 5 & July 5, 7, 9 to 11 & 16 & 24.4 & 30 to 45 & 276.07, $-28.21$ \\
\hline
B18 & S25 chain 0, 2023 & 5 & May 30 to June 9 & 10 & 24.65 & 35 to 50 & 276.66, $-27.54$ \\
B19 & S28 chain 0, 2023 & 5 & May 31 to June 10 & 15 & 24.45 & 40 to 44 & 277.81, $-27.55$ \\
B20 & S22 chain 0, 2023 & 3 & May 31 to June 8 & 11 & 25.24 & 36 to 40 & 277.23, $-27.78$ \\
B21 & S12 chain 0, 2023 & 5 & May 30 to June 9 & 7 & 25.0 & 40 to 42 & 277.71, $-28.02$ \\
B22 & S12 chain 1, 2023 & 4 & May 31 to June 10 & 12 & 24.6 & 34 to 38 & 277.79, $-28.06$ \\
B23 & S2 chain 0, 2023 & 3 & June 1 to 10 & 6 & 25.2 & 38 to 42 & 276.56, $-28.15$ \\
B24 & S6 chain 0, 2023 & 6 & May 30 to June 10 & 12 & 25.4 & 42 to 46 & 277.98, $-28.20$ \\
B25 & N13 chain 0, 2023 & 4 & May 31 to June 9 & 14 & 24.6 & 42 to 48 & 278.17, $-28.55$ \\
B28 & N26 chain 0, 2023 & 3 & June 1 to 9 & 0 & 25.05 & 27 to 46 & 277.04, $-29.04$ \\
\hline
B29 & N25 chain 0, rerun & 5 & July 5, 7 to 9, 11 & 7 & 25.75 & 29 to 47 & 276.70, $-28.98$ \\
B30 & S21 chain 0, rerun & 7 & July 5 to 11 & 12 & 25.30 & 29 to 48 & 276.95, $-27.78$ \\
B31 & S7 chain 1, rerun & 4 & July 5 to 8 & \nodata & 25.62 & 29 to 46 & 278.13, $-28.16$ \\
B32 & S26 chain 1, rerun & 3 & July 5, 8, 9 & \nodata & 25.96 & 33 to 52 & 277.02, $-27.56$ \\
B33 & N10 chain 0, rerun & 6 & July 5 to 9, 11 & 14 & 25.54 & 35 to 52 & 276.98, $-28.61$ \\
B34 & N10 chain 1, rerun & 6 & July 5 to 7, 9 to 11 & 17 & 25.59 & 39 to 58 & 277.00, $-28.49$ \\
B35 & S17 chain 1, rerun & 3 & July 5, 7, 8 & 9 & 25.65 & 40 to 58 & 277.24, $-27.92$ \\
B36 & N16 chain 0, rerun & 5 & July 5 to 9 & 9 & 25.90 & 36 to 54 & 276.98, $-28.76$ \\
\enddata
\tablecomments{Found: chip, chain, and year of the blind detection; rerun: the second search of 2021 July (Section~\ref{sec:rerun}). Nights and dates: the nights in the linked chain. Positions: positions in the ADES files. $r$, measured: magnitude of the chain before the flux-loss correction of Section~\ref{sec:astrom}. $\Delta$: the linker's range of geocentric distance. RA, Dec: J2000 position on the first night listed.}
\end{deluxetable*}

\subsection{Second search of 2021 July} \label{sec:rerun}

The second subtraction (Section~\ref{sec:sub2}) was tested on the CCDs N15, N22, and S16, and then used to search the other \nRerun\ July CCDs again. The images are those of the first and extended searches, so a chain found in both is not two independent detections.

On the \nPlant\ CCDs with planted objects under both subtractions, the median $m_{50}$ goes from \mFiftyOld\ to \mFiftyNew, and the gain per CCD is \dMfiftyLo\ to \dMfiftyHi\,mag with a median of \dMfifty\,mag (Figure~\ref{fig:eff}). These are the three test CCDs and \nPlantAlert\ CCDs with an unidentified chain above the threshold, so they are not a random sample. The $5\sigma$ depth of a night improves by \dDepth\,mag in the median over \nDepth\ pairs of CCD and night; the median per CCD ranges from \dDepthLo\ to \dDepthHi\,mag.

The rate of false tracks is not clearly lower. On the \nRerun\ CCDs, the TNO search gives \falseNew\ chains with comb of 10.2 or more that are not objects of this paper, against \falseOld\ with the first subtraction, but the null searches give \nullNew\ such chains against \nullOld, and the null maximum exceeds 10.2 on \gateNew\ CCDs against \gateOld\ (Figure~\ref{fig:nulls}).

In the \nRerun\ CCDs, \nAlerts\ chains exceed the threshold. Of these, \nReKnown\ are earlier objects: every one with a July chain on these CCDs is found again. On the test CCDs, the search finds B17 again on N22, on five nights, and B12 on S16, on four nights, with a comb of 11.8 below that CCD's null maximum of 12.2. Vetting rejects \nReRej\ chains: \reRejList. All but two of them have a reduced $\chi^2$ of 2.2 to 3.0. The other two, S4 chain~2 and N16 chain~1, run along noisy columns and show no peak on three skipped nights each where S/N of 7 to 12 is expected. Eight are new candidates, B29 to B36. The last one, S3 chain~1 ($r = 25.8$, comb 10.25 against a threshold of 10.2), stays undecided, and we do not count it as a candidate. Its July stacks exceed every control, but forced stacks on the next chip, S4, do not, and in August on chip N1, 8 of 60 controls reach its S/N. That August test has little power: only 2\% of planted objects of this brightness exceed every control there. The second search does not find the rejected first-search chains N3 chain~0, S3 chain~0, S5 chain~1, and S9 chain~0 again; the rejected S3 chain~0 of the second search is a different track.

We add a ninth candidate, B37 (S31 chain~0), that we found by hand below the threshold. The second search has 33 chains with comb of 10.2 or more that do not count, because they stay below the null maximum of their CCD or lie on known bad columns. We checked this list by eye. B37 has a comb of 12.8, and the null maximum of S31 is 13.8. It is the only chain of the 33 with a reduced $\chi^2$ below 1 (0.5), and it lies at least 400 pixels from the noisy columns that hold all 12 null chains of S31 with comb of 10.2 or more. The rule for its image tests was set before we looked at the images, but the choice of the chain was not automatic, so the null searches do not measure its false-alarm rate. On July 7, B37 lies at right ascension $277\fdg48$ and declination $-27\fdg36$ (J2000), and its linker range of geocentric distance is 34 to 51\,au.

The \nNew\ new objects are \newList\ (Tables~\ref{tab:confirmed} and \ref{tab:candidates}), at measured magnitudes of $r = 25.3$ to 26.0. The JPL Small-Body Identification service and the MPC checker list no object that matches in position and motion. Of the \nNew, \nNewPrev\ already have a chain in the earlier search of the same images:
\begin{itemize}
\item B29 (N25 chain 0, comb 13.3) and B32 (S26 chain 1, comb 10.4) lay below the null maxima of their CCDs, 14.4 and 10.8.
\item B30 (S21 chain 0, comb 18.5) was rejected, because its five other nights gave a summed S/N of 2.9 at the predicted pixels where 12.2 was expected. The second search finds it on seven nights, with positions on four of those nights 2 to 4 pixels from the earlier prediction.
\item B33 and B34 (N10 chains 2 and 1, comb 13.5 and 14.3) were not confirmed in August. The second search finds each on six July nights.
\end{itemize}
B31, B35, B36, and B37 have no chain in the earlier search.

Table~\ref{tab:forced} lists forced stacks of the July nights along each track, compared with the same stacks at shifted control positions. With all nights combined, all \nNew\ exceed every control. This test includes the nights that the search selected, so it is weak evidence alone: the chain nights of the rejected S4 chain~2 also exceed every control. The nights that a chain does not use are the more independent test. They exceed every control for B30, B32, B33, B34, B35, and B37, but for B30 and B33 the stacks without motion show star residue on those nights, and for B34 one of the two nights, July 8, belongs to its earlier chain. For B37, we knew of a peak on one of these nights, July 5, before the test; without that night, the combined S/N is 7.0 against a maximum of 6.1 for the controls. For B29 and B36, the skipped nights are too shallow to decide. The July 5 peak of B32 lies 3.2 pixels from the track, outside the limit of 3 pixels set before the test; we keep B32 because its other nights pass. B31 leaves the CCD after its four nights and moves onto chip S6. Forced stacks there on July 10 to 12 reach a combined 7.6 against a maximum of 6.9 for 60 controls, but the dots of July 11 and 12 do not fit one orbit with the July 5 to 8 positions, so the test is undecided. B35 moves onto chip S16 on July 11 and 12, where the forced stacks reach a combined 9.2 against a maximum of 6.9 for 60 controls.

August confirms only B37. B29, B30, and B32 lie on no August CCD, and B35 falls in the gap between S15 and S9 at distances below about 47\,au. For B31, B33, B34, and B36, forced stacks with the second subtraction are compared with 60 controls each. At the brightness of the July chains, the expected combined S/N is 14.3 for B33 and 11.5 for B36, and the stacks reach 7.2 and 7.8. For B34, the best position lies at 31\,au, outside its July range, on star residue. For B31, the best position fits a bound orbit together with the July positions, but 4 of 60 controls reach its S/N, so the test is undecided. A blind August search of chip N14 with the second subtraction, on the predicted path of B36, finds no chain above the threshold. \bAugText

\begin{deluxetable*}{lcccccl}
\tablecaption{Forced stacks of the new objects of the second search\label{tab:forced}}
\tablehead{\colhead{Object} & \colhead{All nights} & \colhead{Control max} & \colhead{Skipped nights} & \colhead{Expected} & \colhead{Control max} & \colhead{August 2021}}
\startdata
B29 & 17.7 & 5.7 & 5.3 & 7.0 & 5.4 & no coverage \\
B30 & 28.2 & 5.5 & 7.7 & 5.6 & 5.1 & no coverage \\
B31 & 20.0 & 5.0 & \nodata & \nodata & \nodata & S5: 10.9, reached by 4 of 60 controls; undecided \\
B32 & 16.0 & 5.7 & 11.9 & 9.0 & 6.0 & no coverage \\
B33 & 26.2 & 5.8 & 9.7 & 6.3 & 8.2 & N8: 7.2, reached by 5 of 60 controls; not confirmed \\
B34 & 25.2 & 5.9 & 11.6 & 11.5 & 4.9 & N8: 9.1, reached by 5 of 60 controls; not confirmed \\
B35 & 17.9 & 7.3 & 11.1 & 10.2 & 6.9 & no useful coverage \\
B36 & 19.1 & 6.3 & 6.6 & 6.8 & 8.3 & N14: 7.8, reached by 6 of 60 controls; not confirmed \\
B37 & 16.2 & 5.6 & 8.2 & 10.3 & 5.9 & \bAugRow \\
\enddata
\tablecomments{Combined S/N of the July nights within 2 pixels of the track, and the highest value among the controls (55 for B29, 100 for B36, and 60 for the others). Skipped nights: the nights on the CCD that the chain does not use, with the S/N expected from the chain's brightness. August 2021: chip and combined S/N of the best position on the predicted path.}
\end{deluxetable*}

\section{Discussion} \label{sec:discussion}

Crowding costs this search in three ways. First, it removes area: 12\% to 19\% of the pixels are masked on a typical night, and another 15\% to 27\% are down-weighted. Second, it adds false tracks: residuals of bright stars produce chains that pass the linker (chip S7 chain 1), and they hide real objects on some nights (B7 in August). Third, it raises the threshold: the null maxima exceed the base threshold of 10.2 on 13 of 35 chip searches, up to 13.62 on chip S5. Even so, the search reaches a median 50\% completeness of $r = 25.3$ per chip with about 80 exposures of 150\,s per night, and the null searches measure the false-alarm level on every chip.

The search needs little data and little computing. It uses no new telescope time: every image comes from the archive of a program with another science goal. A single 150\,s exposure reaches a $5\sigma$ depth of about $r = 24.3$ on the best night (the night depths of Table~\ref{tab:nights} minus $1.25 \log_{10}$ of the number of exposures). Six objects (B1, B2, B4, B7, B9, and B10), at corrected magnitudes of $r = 24.4$ to 25.2, are fainter than that limit, so no single image shows them, yet each passes the detection threshold on three to five nights. Five objects need only three nights, within 2.3 to 5.3 days (Table~\ref{tab:cost}). B6, the brightest, reaches combined S/N 80.5 from 203 exposures over 2.3 days. The pipeline searches one CCD, including the planted-object run, in about 30 minutes on one NVIDIA RTX 5090 consumer GPU, so the 28 July CCDs take about 14 hours of computing.

\begin{deluxetable*}{llcccccc}
\tablecaption{Data behind each blind detection\label{tab:cost}}
\tablehead{\colhead{Object} & \colhead{CCD} & \colhead{Nights} & \colhead{Exposures} & \colhead{Open shutter (h)} & \colhead{Span (days)} & \colhead{Combined S/N} & \colhead{$r$, measured}}
\startdata
B1 & S4 (July) & 5 & 402 & 16.8 & 6.3 & 19.9 & 25.35 \\
B2 & S4 (July) & 3 & 245 & 10.2 & 3.3 & 15.0 & 25.57 \\
B4 & N6 (July) & 3 & 240 & 10.0 & 4.3 & 16.9 & 25.51 \\
B5 & N10 (July) & 4 & 285 & 11.9 & 4.3 & 49.9 & 24.30 \\
B6 & N8 (August) & 3 & 203 & 8.5 & 2.3 & 80.5 & 23.15 \\
\hline
B7 & S7 (July) & 5 & 400 & 16.7 & 6.3 & 23.7 & 25.29 \\
B9 & S26 (July) & 5 & 395 & 16.5 & 4.3 & 22.1 & 24.97 \\
\hline
B8 & S25 (July) & 3 & 200 & 8.3 & 2.4 & 25.3 & 24.23 \\
B10 & S27 (July) & 3 & 233 & 9.7 & 5.3 & 19.9 & 24.98 \\
B11 & S20 (July) & 4 & 314 & 13.1 & 3.3 & 30.4 & 24.46 \\
\enddata
\tablecomments{Nights: nights in the linked chain that passed the threshold. Exposures and open shutter: the $r$ exposures of those nights on the detecting CCD. Span: first to last exposure. Combined S/N: the linked detection. $r$, measured: median stacked magnitude of the chain, before the flux-loss correction of Section~\ref{sec:astrom}.}
\end{deluxetable*}

\subsection{Limits of the data} \label{sec:limits}

This work uses archival images only. We had no telescope time of our own and made no follow-up observations. The data cover one DECam field, about $2\fdg2$ across, on 2021 July 5 to 12 and August 2 to 7 and on six nights in 2023 May and June, and nothing else. This is why three of the ten objects have July-only arcs of about one week, and why B7 and B9 rest on one and two August nights. We searched other archives for deep 2021 images of the field and found none: the Canadian Astronomy Data Centre (CADC), the European Southern Observatory (ESO) archive, and the Subaru archive through its CADC mirror, the Japanese Virtual Observatory (JVO), and the 2021 Subaru program lists. The Subaru archive SMOKA itself was not reachable from our network, so we could not query it directly. The ADES file states these limits in its comment lines. A second opposition, from new observations or a survey such as that of the Vera C. Rubin Observatory, is needed to secure the orbits.

Time-domain programs in the bulge, such as OGLE, the Korea Microlensing Telescope Network (KMTNet), Microlensing Observations in Astrophysics (MOA), and DECam programs like MISHAPS, observe at the cadence that shift-and-stack needs. Their archives can serve as TNO data, as \citet{Mroz2026} show for a bright object in OGLE images; this search shows that the same holds for faint objects in deep DECam images. The difference-imaging and null-search steps carry over to such data, and so does the lesson of Section~\ref{sec:rejected}: in crowded fields, the decisive tests are the skipped-night check and the cutouts, not a brightness filter.

The Galactic Bulge Time Domain Survey of the Roman Space Telescope will observe bulge fields for years at a cadence of minutes. \citet{Gould2014} predicts thousands of Kuiper belt objects in such data. For ground-based microlensing surveys, \citet{Gould2014} estimated about 100 detections. That paper expected image subtraction to leave essentially blank images, with a very small number of artifacts at extremely bright or saturated stars. In our ground-based images, such residuals are common enough to produce false tracks. This effect may be smaller for Roman, because, as \citet{Gould2014} notes, the observing conditions of a space-based survey vary much less.

Each object has at most a one-month arc, so its orbit remains open. A second opposition fixes the orbits and lets the MPC number the objects. The Vera C. Rubin Observatory may recover the brighter objects, B5, B6, B15, and B27, in its survey of the southern sky. Precovery in earlier public DECam data of the region is not yet done: a pilot test on one CCD of 2013 DECam data sampled too few of B2's possible positions to test it.

The search has further limits. Table~\ref{tab:compl} lists the completeness fits and null maxima of the first search only; Figures~\ref{fig:eff} and \ref{fig:nulls} show those of the extended search. The blind August search covers 10 CCDs and serves mainly to recover July candidates. The 2023 objects have arcs of at most 11 days, and the 2023 search reaches about one magnitude less deep than 2021 July. The second subtraction covers the blind searches of 2021 July and of two August CCDs (N14 and S29), not those of the other August CCDs and of 2023. Its candidates B29 to B36 have positions in July only, over 2 to 6 days. The completeness does not yet depend on the rate of motion, and this paper makes no comparison of the number found with a model of the TNO population. The magnitudes come from one band, so the sizes depend on an assumed color and albedo.

\section{Conclusions} \label{sec:conclusions}

\begin{enumerate}
\item A shift-and-stack search with templates from other nights, a quarter-night consistency test, and null searches on each chip works in a crowded Galactic bulge field at Galactic latitude $-7\fdg9$.
\item In 2021 July, the search reaches a median 50\% completeness of $r = 25.3$ per chip, and the null searches set chip thresholds of 10.2 to 13.6 in combined S/N.
\item In the first search of 28 of 62 CCDs, the search finds ten objects at $r = 22.6$ to 25.2. Five are TNOs at 31 to 46\,au with two-month arcs and diameters of about 38 to 117\,km for an albedo of 0.1. B7 (34\,au) and B9 (47\,au) are recovered on one and two August nights. B8, B10, and B11 are July-only candidates with arcs of about one week and loose distances; for B10, the fitted distance lies in a range that the August data exclude.
\item The extended search of 61 CCDs in 2021 July and 61 CCDs in 2023 adds 17 objects. B13, B15, B16, and B17 (33 to 48\,au) are recovered in August, and B26 and B27 are confirmed over 11 days in 2023.
\item A second search of \nRerun\ July CCDs with seeing-matched templates and smaller kernel tiles gains \dMfifty\,mag in $m_{50}$ (median of \nPlant\ CCDs), without a clearly lower rate of false tracks. It finds all \nReKnown\ earlier objects with a July chain on those CCDs and adds \nNew\ objects, \newList. B37 (36\,au), found by hand below the threshold, is recovered on four August nights. The other eight are July-only candidates: August stacks do not confirm B33, B34, and B36, are undecided for B31, and do not cover the others. In total, 14 objects are confirmed and \nCand\ remain single-run candidates.
\item Each blind detection of the first search uses three to five nights of archival images, five of them three nights within 2 to 6 days, although six objects are fainter than the limit of a single exposure; the search of one CCD takes about 30 minutes on one consumer GPU.
\item Archival time-domain surveys of the bulge are a usable source of faint TNOs, and they preview the TNO science of the Roman Galactic Bulge Time Domain Survey.
\end{enumerate}

\section*{Acknowledgments}
We thank the MISHAPS team, M.~T.~Penny, A.~Crisp, and J.~Kl\"uter, whose observations under NOIRLab program 2019A-0315 make this work possible; every image in this paper is theirs. This research is based on data obtained from the Astro Data Archive at NSF NOIRLab. These data are associated with observing program 2019A-0315 (PI M.~Penny). NOIRLab is managed by the Association of Universities for Research in Astronomy (AURA) under a cooperative agreement with the U.S. National Science Foundation. Raw imaging data were processed with the DECam Community Pipeline.

This project used data obtained with the Dark Energy Camera (DECam), which was constructed by the Dark Energy Survey (DES) collaboration. Funding for the DES Projects has been provided by the US Department of Energy, the US National Science Foundation, the Ministry of Science and Education of Spain, the Science and Technology Facilities Council of the United Kingdom, the Higher Education Funding Council for England, the National Center for Supercomputing Applications at the University of Illinois at Urbana-Champaign, the Kavli Institute for Cosmological Physics at the University of Chicago, Center for Cosmology and Astro-Particle Physics at the Ohio State University, the Mitchell Institute for Fundamental Physics and Astronomy at Texas A\&M University, Financiadora de Estudos e Projetos, Funda\c{c}\~ao Carlos Chagas Filho de Amparo \`a Pesquisa do Estado do Rio de Janeiro, Conselho Nacional de Desenvolvimento Cient\'{\i}fico e Tecnol\'ogico and the Minist\'erio da Ci\^encia, Tecnologia e Inova\c{c}\~ao, the Deutsche Forschungsgemeinschaft and the Collaborating Institutions in the Dark Energy Survey. The Collaborating Institutions are Argonne National Laboratory, the University of California at Santa Cruz, the University of Cambridge, Centro de Investigaciones En\'ergeticas, Medioambientales y Tecnol\'ogicas-Madrid, the University of Chicago, University College London, the DES-Brazil Consortium, the University of Edinburgh, the Eidgen\"ossische Technische Hochschule (ETH) Z\"urich, Fermi National Accelerator Laboratory, the University of Illinois at Urbana-Champaign, the Institut de Ci\`encies de l'Espai (IEEC/CSIC), the Institut de F\'{\i}sica d'Altes Energies, Lawrence Berkeley National Laboratory, the Ludwig-Maximilians Universit\"at M\"unchen and the associated Excellence Cluster Universe, the University of Michigan, NSF NOIRLab, the University of Nottingham, the Ohio State University, the OzDES Membership Consortium, the University of Pennsylvania, the University of Portsmouth, SLAC National Accelerator Laboratory, Stanford University, the University of Sussex, and Texas A\&M University. Based on observations at Cerro Tololo Inter-American Observatory, NSF NOIRLab (NOIRLab Prop. ID 2019A-0315, PI: M.~Penny).

This work has made use of data from the European Space Agency (ESA) mission Gaia (\url{https://www.cosmos.esa.int/gaia}), processed by the Gaia Data Processing and Analysis Consortium (DPAC, \url{https://www.cosmos.esa.int/web/gaia/dpac/consortium}). Funding for the DPAC has been provided by national institutions, in particular the institutions participating in the Gaia Multilateral Agreement. This work uses the JPL Small-Body Identification service and the services of the Minor Planet Center.

The analysis code and first draft were written with an AI assistant (Claude). The authors verified all results.

\facilities{Blanco (DECam)}

\software{Astropy \citep{Astropy2022}, NumPy \citep{Harris2020}, SciPy \citep{Virtanen2020}, PyTorch \citep{Paszke2019}, Find\_Orb \citep{Gray2022}}

\section*{Data availability}

The images are public in the NOIRLab Astro Data Archive under program 2019A-0315. The ADES files, with 425 positions of 31 objects, were submitted to the MPC on 2026 December 12, 18, 19, and 28. The analysis code is available from the authors on request.

\bibliographystyle{aasjournal}
\bibliography{refs}

\end{document}